\pdfoutput=1
\documentclass[aps,prapplied,reprint,superscriptaddress,nofootinbib,floatfix]{revtex4-2}
\usepackage{lmodern}
\usepackage[T1]{fontenc}
\usepackage{amsmath,amssymb,bm}
\usepackage{graphicx}
\usepackage{booktabs}
\usepackage{array}  
\usepackage[hidelinks]{hyperref}

\begin{document}

\title{Quantum chip seismology: Locating and classifying correlated errors from error-correction syndromes}
\author{Saroj Baral}
\email{sb2ek@mtmail.mtsu.edu}
\affiliation{Middle Tennessee State University, Murfreesboro, Tennessee 37132, USA}

\begin{abstract}
Quantum error correction suppresses independent errors exponentially, so rare correlated events
set its error floor. High-energy impacts raise the error rates of many qubits at once, and faulty
qubits, such as ones that leak or couple to a defect, produce errors that recur for many cycles. Such
events are usually studied with monitor qubits, on-chip resonators or external particle detectors,
and syndromes have been used to detect simulated impacts and estimate their center. We show that the
syndromes a running code already measures form a sensor array for its own chip, much as a network
of seismometers locates an earthquake. A likelihood inversion of the syndromes jointly estimates each
event's position, onset, strength and footprint, and a classifier separates impacts from faults of
single qubits. In circuit-level simulation the locator locates impacts to about 1--1.4 qubit spacings, and
injections into real data validate the classifier. Applied to public data from two generations of
Google processors, the syndromes show that extended error bursts are about 210 times rarer per cycle
in a Willow distance-29 repetition code than in the 2022 codes. When counting only bursts that raise at
least half of a patch's checks by 0.035 per cycle, such bursts are at least 45 times rarer on a 105-qubit
Willow chip. Four outlier qubits cause 78\% of the single-qubit faults on that chip. In the
distance-29 code, the syndromes isolate the population of correlated events, about one per hour,
that has been implicated in its error floor. Beyond their known sub-millisecond decay and spatial
grouping, the syndromes localize three of the six largest events and show that the events appear in
both the syndromes and raw outcomes as symmetric measurement errors, consistent with impacts that
shift qubit frequencies. Error correction can thus double as a continuous diagnostic of the chip it runs on.
\end{abstract}
\maketitle

\section{Introduction}
\label{sec:intro}

Rare correlated errors set the logical error floor of today's best superconducting error-correcting
codes. Even on Google's Willow processors, correlated events arriving about once per hour limit a
distance-29 repetition code~\cite{google2024below}, and a radiation burst sets the lowest floor of
a surface-code stability experiment~\cite{eickbusch2026}. Quantum error correction suppresses
independent physical errors exponentially with code distance~\cite{dennis2002,fowler2012,google2021,
google2023suppressing,google2024below}, but two correlated mechanisms break that premise. A
\emph{high-energy impact event}, the absorption of a cosmic-ray muon or a gamma ray in the chip,
raises the error rates of many qubits at
once~\cite{vepsalainen2020,cardani2021,martinis2021,wilen2021,mcewen2022}. A faulty qubit, for
example one that leaks out of its computational states, produces errors that recur over many
cycles~\cite{varbanov2020,mcewen2021leak,miao2023}. The diagnostic question is whether we can tell
where a burst started and distinguish it from a single faulty qubit using only what the running
code already records.

Most measurements of correlated events use dedicated hardware. Interleaved monitor
qubits revealed that impacts on gap-engineered chips cause bursts of phase
errors~\cite{kurilovich2026}. Transmon qubits run as relaxation sensors localize impacts and
estimate their deposited energy by fitting a phonon-propagation model to correlated
relaxation~\cite{celi2026}, on-chip resonator arrays perform seismometry by triangulating phonon
arrival times~\cite{valenti2026}, and external scintillators tag muons in
coincidence~\cite{harrington2025,li2025}. Paired with an accelerometer, dedicated relaxation
measurements also distinguish radiation from cryostat vibration~\cite{binney2026}. Dedicated sensors have also been proposed to flag events for error mitigation~\cite{orrell2021,fink2024squat}. Each of these sensors
costs qubits, wiring or laboratory equipment, and each observes the chip alongside the code rather
than through it.

A running code already records where and when errors occur. In every cycle, about once per
microsecond, each check reports a detection event when its parity changes, and the decoder uses
these syndromes to correct errors. In aggregate, syndromes also serve to fit detector error
models~\cite{arms2025,combes2014,fowler2014,kelly2016,wagner2023,gicev2024}, estimate logical error
rates~\cite{takou2026}, detect drift~\cite{hoyt2026}, flag leakage and burst
intervals~\cite{varbanov2020,miao2023,eickbusch2026} and adapt decoding to a
burst~\cite{bausch2024}. Some also locate the burst, all in simulation. Q3DE~\cite{suzuki2022q3de}
flags anomalous checks and estimates a burst's position and onset to adapt decoding.
Reference~\cite{vallero2025} detects impacts on surface codes from the syndromes and estimates their
center and the area they affect. Reference~\cite{nayak2026} infers a radiation-induced
quasiparticle density from the syndromes to set the priors of its decoder. We extend this to a joint estimate of each event, where it struck, when it began,
how strongly it acted and how far it spread, with calibrated uncertainty, and to telling an impact
from a faulty qubit.

\begin{figure*}[!tbp]
\centering
\includegraphics{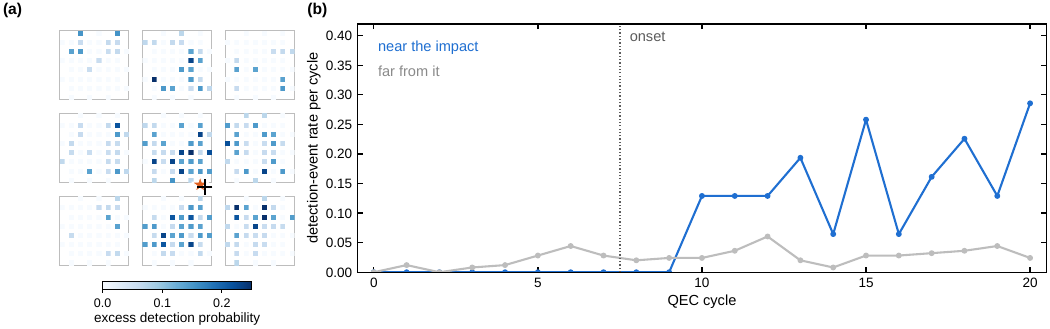}
\caption{\textbf{Syndromes locate an impact between code patches with no added sensors.} (a)~Excess detection probability of each check
after onset, for one simulated impact in the gap between patches of a $3\times3$ chip of distance-7
surface codes, in a single 20-cycle shot with onset at cycle 8, amplitude $0.12$ and footprint 3
qubit spacings. Star: true impact. Plus sign: position recovered from the
syndromes alone. (b)~Detection-event rate per cycle of the checks within 4.5 qubit spacings of the
impact (blue) and of those more than 10 qubit spacings away (gray). Dotted line: onset.}
\label{fig:concept}
\end{figure*}

Seismology solves this problem for earthquakes. A network of seismometers locates an earthquake
from the signals it leaves at each station, without an instrument at the epicenter, a principle
that cryogenic particle detectors~\cite{supercdms_pos} and resonator arrays~\cite{valenti2026}
already use with dedicated sensors. On a quantum chip, each check of the running code is a station.
Figure~\ref{fig:concept} follows one simulated impact in the gap between the patches of a tiled
chip. Before onset, the checks near the impact and those far from it fire only at their background
rate (Fig.~\ref{fig:concept}b). From the onset cycle on, the checks near the impact fire far more
often, and the pattern of this excess across the chip (Fig.~\ref{fig:concept}a) encodes the
impact's position, onset, strength and footprint. A likelihood inversion of the syndromes recovers
these parameters, marked by the plus sign next to the true impact. All patches share one substrate
and see the same impact, so a chip tiled with code patches acts as one detector array. A faulty
qubit leaves a different, local pattern, so the full pipeline runs in three steps: flag each event,
classify it as an impact or a single-qubit fault, and locate the extended bursts.

We present \emph{quantum chip seismology}, which locates and classifies correlated events from the
syndromes of a running code alone. A likelihood locator inverts a single shot, its
asymptotic precision accounts for the correlations of circuit-level syndromes, and an
empirical-null classifier, validated by injection, separates impacts from faults of single qubits.
On a simulated $3\times3$ chip of distance-7 patches, joint inversion of all patches raises
detection from 34\% to 91\% and cuts the median error from $5.9$ to $1.4$ qubit spacings. At fixed
positions inside the array, its error comes within $1.07$--$1.28\times$ of its asymptotic precision.
The locator keeps its accuracy on events from phonon transport and from phase-wrapping frequency
shifts, physics it does not model. On distance-$\geq5$ codes the classifier never labels an
injected single-qubit fault as extended.

Applied to the public syndrome data of two Google processor
generations~\cite{google2023suppressing,google2024below}, the method yields three findings. First,
extended bursts are about $210\times$ rarer per cycle in the Willow distance-29 repetition code
than in the 2022 codes. Under one common physical threshold, which selects bursts that last tens of
shots, they are at least $45\times$ rarer on a 105-qubit Willow chip. Second, four outlier qubits
cause 78\% of the single-qubit faults on that chip. Third, in the distance-29 code the syndromes
isolate the population of events, about one per hour, implicated in its error floor. Their
sub-millisecond decay and spatial grouping were reported with the data~\cite{google2024below}. The
syndromes add calibrated positions for three of the six largest events and show that the events
appear as symmetric measurement errors, the signature of an impact that shifts qubit frequencies. Where the monitor
qubits of Ref.~\cite{kurilovich2026} and the resonators of Ref.~\cite{valenti2026} were added specifically for
diagnostics, here the running code itself supplies the position, decay and error type.
Section~\ref{sec:background} reviews syndromes and the physics of correlated events,
Sec.~\ref{sec:method} develops the inversion and the classifier, Sec.~\ref{sec:results} validates
them in simulation and applies them to hardware, and Sec.~\ref{sec:discussion} discusses
implications and limits.

\section{Background}
\label{sec:background}
\label{sec:bg_syndromes}
\label{sec:bg_events}

A surface-code memory stores a logical qubit in a grid of data qubits, and the repetition code is
its one-dimensional version, a chain that protects against either bit flips or phase flips, not
both~\cite{dennis2002,fowler2012,google2021}. A code of distance $d$ spans $d$ data qubits along a
logical operator and requires at least $(d+1)/2$ physical errors to cause a logical error. Measure
qubits between the data qubits measure the code's stabilizers once per \emph{cycle}, and one
execution of $T$ cycles forms a \emph{shot}. In each cycle, a measure qubit is entangled with its
data-qubit neighbors by controlled-$Z$ (CZ) gates placed between two Hadamard gates, then measured
and reset. We call a physical stabilizer together with its measure qubit a \emph{check}, whereas a
\emph{detector} is a space-time parity comparison used by the decoder. In bulk cycles a detector
compares two consecutive outcomes of the same check, which is deterministic without errors, and a
\emph{detection event} is a flipped detector. A
data-qubit error flips, in the same cycle, the detectors of the checks that contain the qubit and
anticommute with the error, a \emph{space-like} pattern. A measurement error flips the detectors of
its check in two consecutive cycles, a \emph{time-like} pattern. Under independent noise, a minimum-weight perfect matching decoder~\cite{pymatching} pairs
detection events using a detector error model. Distances in this paper are in qubit spacings, the
distance between neighboring data qubits.

Clusters of detection events have two physical origins. Ionizing radiation deposits energy in the
substrate as high-frequency phonons, which break Cooper pairs. The resulting quasiparticles tunnel
across Josephson junctions and relax many qubits at once~\cite{wilen2021}, across the whole array
for tens of milliseconds on chips without countermeasures~\cite{mcewen2022}. Gap engineering of the
junctions suppresses this relaxation~\cite{mcewen2024gap,pinckney2026}, though less than expected
because phonons thermalize slowly~\cite{nho2026}, and phonon traps shorten the
bursts~\cite{iaia2022}. On gap-engineered chips the main remaining effect of an impact is a shift of
qubit frequencies, lasting about a millisecond, that causes correlated phase
errors~\cite{kurilovich2026}. Faulty qubits are the second origin. A qubit coupled to a
two-level-system defect~\cite{klimov2018}, a qubit that leaks~\cite{varbanov2020,miao2023} or a measure qubit with
poor readout produces errors that recur around that one qubit. A measure qubit with faulty readout
causes its own check to fire in consecutive cycles, a time-like signature, and a faulty data qubit causes the checks
that share it to fire in the same cycle, a space-like signature. An impact instead elevates many checks
with a spatial profile.

\section{Inferring events from syndromes}
\label{sec:method}
\label{sec:methods}

The method works in three stages, mirroring seismology~\cite{allen1978}: triggering on a signal,
discriminating the event type, and inverting for the epicenter. A scan first flags candidate events.
On a running chip it is the likelihood ratio of Sec.~\ref{sec:step}, evaluated shot by shot. On the
public archives, with up to $2\times10^7$ shots, it is a robust $z$-score of the detection-event
count per shot, which is far cheaper (Appendix~\ref{sec:real}). A classifier then labels each
candidate as an impact or a fault of one qubit (Sec.~\ref{sec:classify}). A locator finally inverts
each impact for its position, onset, strength and footprint. The locator rests on a forward model,
which specifies how an event raises the error rates of the qubits around it, and on a likelihood,
which maps those error rates into probabilities for the detection events of one shot.

\subsection{Forward model}
\label{sec:forward}
\label{sec:notation}

An impact lands at position $\bm r_0=(x_0,y_0)$ in cycle $t_0$ and raises the error rate of every
qubit near it. The forward model gives qubit $q$ in cycle $t$ the depolarizing probability
\begin{equation}
  \begin{split}
  p_q(t) = p_0 + \min\!\Big(\tfrac12,\ &\chi(\bm r_q)\, A\, F\big(|\bm r_q-\bm r_0|;\lambda\big)\\
           &\times e^{-(t-t_0)/\tau}\,\mathbf{1}[t\ge t_0]\Big),
  \end{split}
  \label{eq:forward}
\end{equation}
where $p_0$ is the background error rate, $A$ the burst amplitude, $\tau$ its decay time and $F$
a footprint of length $\lambda$. Two footprint families cover the expected shapes,
\begin{equation}
  F_{\exp}(r;\lambda) = e^{-r/\lambda}, \qquad
  F_{\rm pow}(r;\lambda) = \frac{1}{1+(r/\lambda)^2}.
  \label{eq:footprint}
\end{equation}
The exponential follows the phenomenological profile of earlier burst studies, whereas the power law
captures the $r^{-2}$ tail of ballistic phonon flux spreading in two dimensions. Neither is a
transport law.
Both are smooth single-scale surrogates, and Sec.~\ref{sec:robust} tests the estimator on events
from transport and frequency-shift models that follow neither. The susceptibility $\chi\ge0$ is a
local gain. Phonon traps have $\chi<1$, defective regions have $\chi>1$, and $\chi\equiv1$ by
default. On chips without gap engineering, measured bursts relax over about $10^4$ cycles, far longer than a
surface-code shot, so the locator treats a burst within one shot as a step in time. The millisecond
events of Sec.~\ref{sec:hourly} decay within the fit window, and Secs.~\ref{sec:robust}
and~\ref{sec:hourly} test the step model on such events. Simulations insert single-qubit depolarizing channels of strength
$p_q(t)-p_0$ after every measure-and-reset layer of a circuit-level noisy memory circuit in
Stim~\cite{stim}.

\subsection{Likelihood of the detection events}
\label{sec:obs}

The likelihood works with detectors. Detector $k$ sits at the position $\bm r_k$ of its measure
qubit (its \emph{site}) and in cycle $t_k$. Positions use chip coordinates in which neighboring
data qubits are two units apart, so one qubit spacing is two coordinate units. All distances and
footprints are reported in qubit spacings. A chip with several patches puts all its detectors in one
coordinate frame. Without an event, detector $k$ fires with probability $b_k$, which we measure on
burst-free shots: $5\times10^4$ simulated shots, or the quiet shots of a hardware run. The event
flips the detector with probability $\pi_k$, and the detector fires when exactly one of the two
flips occurs,
\begin{equation}
  q_k = b_k(1-\pi_k) + \pi_k(1-b_k) = b_k + (1-2b_k)\,\pi_k .
  \label{eq:xor}
\end{equation}
The event's flip probability follows the forward model, $\pi_k = \min(\tfrac12, s\,w_k\,g_k(\bm\theta))$, with
\begin{equation}
  \begin{split}
  g_k(\bm\theta) &= F\big(|\bm r_k-\bm r_0|;\lambda\big)\,e^{-(t_k-t_0)/\tau}\,\mathbf{1}[t_k\ge t_0],\\
  \bm\theta &= (x_0,y_0,t_0,\lambda).
  \end{split}
  \label{eq:gk}
\end{equation}
Here $s$ is the event's strength in detector units and $w_k=\chi(\bm r_k)$. The decay time $\tau$
is fixed, and the locator below takes $\tau\to\infty$. Treating the detectors
of one shot as independent given $\bm\theta$, the log-likelihood of the detection-event vector
$\bm e$ is
\begin{equation}
  \begin{aligned}
  \ell(\bm\theta,s) &= \sum_k \Big[e_k \log q_k + (1-e_k)\log(1-q_k)\Big],\\
  \ell_0 = \ell\big|_{s=0} &= \sum_k \Big[e_k \log b_k + (1-e_k)\log(1-b_k)\Big].
  \end{aligned}
  \label{eq:loglik}
\end{equation}
Detectors are not independent in a real circuit, since one data-qubit error flips several of them.
Section~\ref{sec:sandwich} measures what this approximation costs.

\subsection{Locating and detecting an event}
\label{sec:mle}
\label{sec:step}

A burst is a step in time, so the likelihood depends on the data only through counts per site. For
an onset $t_0$, let $N_j(t_0)$ be the number of detectors at site $j$ from cycle $t_0$ on and
$K_j(t_0)$ the number of detection events among them,
\begin{equation}
  \begin{aligned}
  K_j(t_0) &= \sum_{k:\,j(k)=j,\ t_k\ge t_0} e_k ,\\
  N_j(t_0) &= \#\{k: j(k)=j,\ t_k\ge t_0\}.
  \end{aligned}
  \label{eq:suff}
\end{equation}
With the backgrounds of each site replaced by their mean $\bar b_j$, the part of
Eq.~\eqref{eq:loglik} after onset becomes a sum of binomial terms,
\begin{equation}
  \begin{aligned}
  \ell_{\rm post}(\bm\theta,s) &= \sum_j \Big[K_j\log q_j + (N_j-K_j)\log(1-q_j)\Big],\\
  q_j &= \bar b_j + (1-2\bar b_j)\,s\,w_j\,F(|\bm r_j-\bm r_0|;\lambda),
  \end{aligned}
  \label{eq:binom}
\end{equation}
and in the log-likelihood ratio $\ell-\ell_0$ the detectors before onset cancel, leaving
$\Delta\ell(\bm\theta,s)=\ell_{\rm post}(\bm\theta,s)-\ell_{\rm post}(\bm\theta,0)$. The counts are suffix sums over cycles, computed once per
shot, so one evaluation of the likelihood costs one term per site rather than one per detector. A
chip with several patches simply sums the terms of all its sites, because the patches' detection
events are independent given the impact. We call the maximizer of $\Delta\ell$ the
\emph{locator}. It profiles out the strength $s$, in which the likelihood is strictly concave, and
searches position, onset and footprint on a coarse-to-fine grid that extends beyond the patches,
so impacts in gaps and outside the array can be fitted (Appendix~\ref{sec:inference}).

The detection statistic is the generalized log-likelihood ratio
\begin{equation}
  \Lambda(\bm e) = \max_{\bm\theta,\,s\ge0}\ \ell(\bm\theta,s) - \ell_0 .
  \label{eq:glrt}
\end{equation}
Wilks' theorem does not apply~\cite{self1987,davies1987}, because $\bm\theta$ is undefined when $s=0$, $s=0$ lies on the
boundary of its domain, and correlated detectors make Eq.~\eqref{eq:loglik} a composite likelihood.
The threshold $\Lambda^\star$ is therefore the 99th percentile of $\Lambda$ over 200 to 1000
burst-free shots, depending on the study (Table~\ref{tab:params}), a 1\% false-alarm rate. Localization errors are reported for
detected events only.

\subsection{Precision of the locator}
\label{sec:crb}
\label{sec:sandwich}

The Fisher information of the binomial model~\eqref{eq:binom}, with parameters
$\bm\vartheta=(x_0,y_0,s,\lambda)$, is
\begin{equation}
  \mathcal{I}(\bm\vartheta) = \sum_j \frac{N_j}{q_j(1-q_j)}\,
  \nabla_{\!\bm\vartheta} q_j\,\nabla_{\!\bm\vartheta} q_j^{\!\top} .
  \label{eq:fisher}
\end{equation}
The position block of its inverse, $\bm C_{\bm r_0}$, gives the Cram\'er--Rao bound on the root-mean-square (RMS)
position error of any unbiased estimator,
\begin{equation}
  \sqrt{\mathbb{E}|\hat{\bm r}_0-\bm r_0|^2} \;\ge\; \sqrt{\operatorname{tr}\bm C_{\bm r_0}} ,
  \label{eq:crb}
\end{equation}
evaluated at the true onset. This bound assumes independent detectors. Real syndromes break that
assumption, since one data-qubit error flips up to four detectors and one measurement error flips
the detectors of its check in two consecutive cycles. Equation~\eqref{eq:binom} is therefore a
\emph{composite} likelihood~\cite{lindsay1988,varin2011}, and the forward model is misspecified, so the fit converges to a
pseudo-true parameter $\bm\vartheta^\star$. The locator's asymptotic covariance is then the inverse
Godambe information~\cite{white1982,varin2011},
\begin{equation}
  \bm V = \bm H^{-1}\bm J\,\bm H^{-1},\qquad
  \bm J = \operatorname{Cov}\!\big[\nabla_{\!\bm\vartheta}\,\ell_m(\bm\vartheta^\star)\big],
  \label{eq:sandwich}
\end{equation}
where $\ell_m$ is the composite log-likelihood of shot $m$ and $\bm H$ is the Fisher information
or the negative mean observed Hessian. The position block of $\bm V$ is the \emph{sandwich precision}, the
precision this estimator can reach on correlated syndromes. We estimate it from 200 circuit-level
shots per impact position (Appendix~\ref{sec:inference}).

\subsection{Classifying events}
\label{sec:classify}

The classifier assigns every candidate event one of five classes from syndromes alone.
\emph{Extended} events raise a footprint of several checks. \emph{Measure} and \emph{data} events
are faults of one measure or data qubit. \emph{Two-fault} events are two single-qubit faults active
at once, and \emph{unresolved} events are those the rules cannot assign. On the chain, extended also
covers events that raise nearly every check (chip-wide).

The classifier compares each check with its own quiet behavior. Over an event window, the excess
$\delta_j$ of check $j$ is its detection rate minus its quiet-time rate, and its significance is
$z_j=\delta_j/\sigma_j$. The scale $\sigma_j$ comes from an empirical null, the spread of the same
statistic over quiet windows of the same data. A binomial $\sigma_j$ is several times too small on
hardware, because cycles are correlated and rates drift. A check is \emph{elevated} when $z_j>4$.

At the hottest check $h$, the check with the largest excess (on patches, the largest $z_j$), two
features identify the \emph{culprit}, the single qubit that best explains the excess. The time-like feature
$\Delta_{\rm time}$ is the excess lag-1 self-covariance of $h$, which a measurement error raises by
flipping $h$ in two consecutive cycles. The space-like feature $\Delta_{\rm space}$ is the excess
same-cycle covariance of $h$ with the other checks of an adjacent data qubit, which a data-qubit
error raises by flipping them together. Both are raw excess covariances. The culprit is the measure qubit of $h$
when the time-like feature is the larger, and otherwise the data qubit with the largest space-like
feature. An event is
single-qubit when the culprit explains nearly all elevated checks, two-fault when one further qubit
explains the rest, and extended when several elevated checks remain unexplained. The thresholds
adapt to the geometry of chains and patches (Appendix~\ref{sec:classrules}).

Injected events validate the classifier. Data-qubit faults, measurement faults and impacts with
known parameters enter quiet stretches of the same real runs or simulated null shots, and the
classifier labels them with the null rebuilt from the modified data (Sec.~\ref{sec:taxonomy}).

\section{Results}
\label{sec:results}

\subsection{Locating an event from syndromes}
\label{sec:accuracy}

\begin{figure}[!tbp]
\centering
\includegraphics{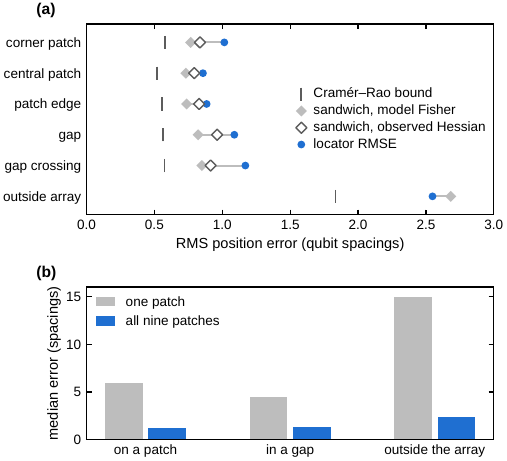}
\caption{\textbf{Joint inversion across patches approaches its asymptotic precision and cuts median error from 5.9 to 1.4 qubit spacings.} (a)~RMS position error of the locator
(circles), the independent-detector Cram\'er--Rao bound (bars) and the asymptotic sandwich
precision with the model Fisher information (filled diamonds) and with the observed Hessian (open
diamonds, omitted outside the array, where it is ill-conditioned), from 200 circuit-level shots per impact position on a $3\times3$ chip of
distance-7 patches. (b)~Median error of 300 random impacts, by impact region, located from the
central patch's syndromes alone or from all nine patches jointly. Detection probability at a 1\%
false-alarm rate rises from 41\% to 94\% on a patch, from 47\% to 95\% in a gap and from 15\% to 83\%
outside the array.}
\label{fig:accuracy}
\end{figure}

The locator comes within $1.07$--$1.28\times$ of its own asymptotic precision. We test it on
circuit-level simulations of a $3\times3$ chip of distance-7 surface-code patches
(Fig.~\ref{fig:accuracy}a). Detector correlations, the cost of real circuit-level syndromes,
inflate the position variance by $1.8$--$2.2\times$ over the independent-detector Cram\'er--Rao
bound. We test five fixed positions inside the array: on patches, on their edges, in the gaps
between them, and at gap crossings. Searching over the onset as well, the locator reaches an RMS error
of $0.9$--$1.2$ qubit spacings with bias below $0.17$ qubit spacings. Against the sandwich precision built on the model Fisher
information it is within $1.17$--$1.38\times$. The observed Hessian, which stays valid under
misspecification, predicts a precision about 10\% looser, and the locator comes within
$1.07$--$1.28\times$ of it. Outside the array the estimator is pulled inward by $1.1$ qubit
spacings, and its RMS error of $2.6$ matches the sandwich precision of $2.7$.

A tiled chip works as one detector array, with no added sensor (Fig.~\ref{fig:accuracy}b). Joint
inversion of all nine patches' syndromes, in place of one patch's, raises detection at a 1\%
false-alarm rate from 34\% to 91\% and cuts the median error from $5.9$ to $1.4$ qubit spacings. The
gain is largest where a single patch is blind. The array locates impacts in the gaps between
patches to $1.4$ qubit spacings, against $4.5$ for one patch, and impacts outside the array to
$2.4$, against $15$. The check with the largest excess over its background, taken as the position, misses by a
median of $3.9$ qubit spacings, and the locator is closer on 84\% of events. The Cram\'er--Rao
bound, taken as the median over impact positions at amplitude $0.05$ and $p_0=10^{-3}$, keeps
falling with array
size, from $5.9$ qubit spacings for one patch to $1.4$ for $3\times3$ and $1.1$ for $4\times4$,
where it levels off (Appendix~\ref{sec:crbscale}). For one patch and $3\times3$ it happens to match the empirical medians above,
which condition on detected events. Lower physical error rates help weak events most. The bound for a
weak burst (amplitude $0.01$ on a distance-11 patch) halves when the physical error rate falls from $3\times10^{-3}$ to $10^{-4}$.

\subsection{Robustness to unmodeled physics}
\label{sec:robust}

\begin{figure*}[!tbp]
\centering
\includegraphics{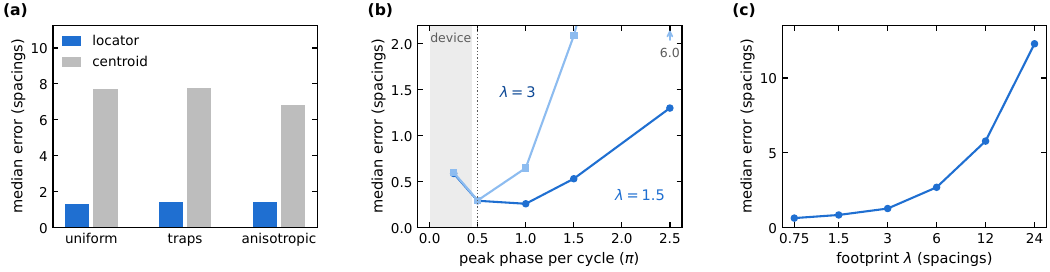}
\caption{\textbf{The locator holds its accuracy on unmodeled phonon-transport and frequency-shift bursts.} (a)~Median localization error on detected
impacts from a phonon and quasiparticle transport model, for the likelihood locator (1.32, 1.42 and
1.40 qubit spacings) and a centroid baseline (6.8--7.8). (b)~Median error against the peak phase per
cycle of frequency-shift bursts on the Willow distance-29 layout, with data qubits fully decoupled.
Gray band: the physical range of the device. Dotted line: $\phi=\pi/2$, beyond which the detector rate
falls. (c)~Median error on detected impacts against the true footprint scale at fixed deposited energy.
Peak error probabilities are capped at $0.5$, which binds at the smallest $\lambda$. Detection probability is 79\% at $\lambda=0.75$, 97--100\% at $\lambda=1.5$--$3$, 57\% at $\lambda=12$
and 25\% at $\lambda=24$ qubit spacings.}
\label{fig:robust}
\end{figure*}

The locator keeps its accuracy on events that its own model did not generate. Testing on data drawn
from the fitted model would overstate accuracy, so two independent forward models generate test
events that follow neither footprint of Eq.~\eqref{eq:footprint} nor depolarizing noise
(Fig.~\ref{fig:robust}).

Transport-model events are located as well as model events once detected. A reduced phonon and
quasiparticle transport model stands in for full phonon Monte Carlo such as G4CMP~\cite{g4cmp}. It
propagates phonons by quasi-static diffusion with reflecting edges, absorbing trap stripes that
shadow the far side of the chip, or 3:1 anisotropy. Quasiparticles then diffuse and recombine and
cause relaxation-type, $Z$-biased errors (Appendix~\ref{sec:pde}). These events are harder to
detect, with detection probabilities of 35--43\% at a 1\% false-alarm rate. The detected ones are located to median errors of
$1.32$, $1.42$ and $1.40$ qubit spacings for the three variants, and a single-shot version of the
weighted centroid of Ref.~\cite{vallero2025} on the same events is about $5\times$ worse (Appendix~\ref{sec:baselines}).

Frequency-shift events, the mechanism expected on gap-engineered chips~\cite{kurilovich2026}, are
located to $0.3$--$0.7$ qubit spacings. On the real layout of the Willow distance-29 repetition code,
we simulate frequency shifts that dephase the measure qubits during the $74$~ns between their two
Hadamard gates (Appendix~\ref{sec:deltaf}). A detector compares two consecutive outcomes, so its rate $\tfrac12\sin^2\phi$ peaks at a phase
$\phi=\pi/2$ and vanishes at $\phi=\pi$, where the outcome flips every cycle. Strong events
therefore have a dark core. The locator holds its accuracy up to $\phi=\pi$, twice the largest phase
expected on this device, and degrades beyond it for broad footprints, whose dark core covers most of
the chain (Fig.~\ref{fig:robust}b).

Sharp footprints are located best once detected, and broad, chip-wide ones worst, at fixed
deposited energy (Fig.~\ref{fig:robust}c). Phonon traps~\cite{iaia2022}, which confine footprints,
therefore also make impacts easier to locate. Faults of a single qubit, such as leakage or a
two-level-system defect, trigger the impact detector in only 1--10\% of cases
(Appendix~\ref{sec:baselines}). This is before classification, and the classifier labels no injected
fault as extended (Sec.~\ref{sec:taxonomy}).

\subsection{Uses of a located event}
\label{sec:payoff}

A located event can inform either the decoder or the operator, and the operator gains more. A two-pass
decoder tests the first use~\cite{suzuki2022q3de,nayak2026}. It locates the burst from the shot's
own syndromes, rebuilds the detector error model with the fitted footprint and strength, and decodes
again with minimum-weight perfect matching~\cite{pymatching} (Appendix~\ref{sec:decoding}). Without
a detected event it keeps the static model. After an exploratory run, we fixed the primary test in
advance (distance 11, amplitudes $\geq0.05$) and ran it on fresh seeds. It compares the same shots
under the static model, the event-aware model and an oracle that knows the true impact.

\begin{table}[!tbp]
\centering
\caption{\textbf{Event-aware decoding.} Logical error rate of burst-hit shots under the static,
located-event and true-impact (oracle) models, for amplitudes $\geq0.05$, with 12{,}000 shots at $d=7$, 11
and 3{,}000 at $d=15$. One-sided paired McNemar test, with 95\% confidence intervals (CI) on the
relative reduction. Gap closed: share of the static-to-oracle gap recovered.}
\label{tab:decode}
\footnotesize\setlength{\tabcolsep}{3pt}
\begin{tabular}{@{}rcccccc@{}}
\toprule
 & \multicolumn{3}{c}{logical error rate, \%} & reduction, \% & & gap \\
\cmidrule(lr){2-4}
$d$ & static & located & oracle & (95\% CI) & $p$ & closed \\
\midrule
7 & 19.78 & 18.22 & 17.82 & 7.9 (4.2--11.4) & $2\times10^{-5}$ & 0.80 \\
11 & 7.11 & 6.48 & 6.25 & 8.8 (2.9--14.6) & 0.003 & 0.73 \\
15 & 2.67 & 2.43 & 2.40 & 8.8 ($-15$ to 28) & 0.26 & 0.88 \\
\bottomrule
\end{tabular}
\end{table}

Event-aware decoding lowers the logical error rate of burst-hit shots by 8--9\% at distances 7 and
11 and recovers 73--80\% of what perfect knowledge of the impact gives (Table~\ref{tab:decode}). At
distance 15 the effect has the same size, but burst failures are too rare in 3{,}000 shots to be
significant. The ceiling itself is low. Even the oracle lowers the rate by only 10--12\%, because
the bursts tested cover a patch from onset to the end of the shot at distances up to 15. Such a burst
leaves little for reweighting to exploit, and in our tests a
location taken from neighboring patches did not raise the ceiling. Within a patch, the located event
is a modest bonus for decoding.

For the operator, located events accumulate into maps of the chip. In simulation, a $3\times3$ array
locates a weak recurring source of events in a gap between patches, such as a contamination
speck, to $0.2$--$0.8$ qubit
spacings from 25--400 events, where a single patch misses it by $8$--$9$ qubit spacings
(Appendix~\ref{sec:population}). Tracking is cheap enough to run alongside a decoder. The per-check counts cost one addition per
check per cycle, $4$~$\mu$s per cycle for the 432 checks of a $3\times3$ chip of distance-7 patches
in unoptimized single-core Python, and far less in compiled code. The full inversion takes about
two and a half minutes per event, which suits offline diagnosis of events that arrive about hourly
(Appendix~\ref{sec:baselines}).

\subsection{Correlated events on two processor generations}
\label{sec:taxonomy}
\label{sec:bg_data}

Across two generations of Google Quantum AI processors, detectable extended bursts drop sharply on
Willow, leaving four outlier qubits as the main source of correlated events on the 105-qubit chip.
We apply the pipeline to public detection events from two releases. The 2022
dataset~\cite{google2023suppressing} comes from a 72-qubit Sycamore-generation processor without
gap engineering. It holds distance-3 and distance-5 surface codes and a distance-25 repetition
code, $1.1\times10^8$ cycles in all. The Willow dataset~\cite{google2024below} comes from two
gap-engineered chips. A 105-qubit chip ran surface codes of distance 3, 5 and 7 ($2.4\times10^9$
cycles over 14 patches), and a 72-qubit chip ran a distance-29 repetition code ($2\times10^{10}$
cycles, 1000 cycles per shot) whose raw measurement outcomes are also public. Shots are stored in
acquisition order. The 105-qubit release does not state this, but its temporal correlations support
it. An event that outlasts a shot therefore appears as a run of shots with excess detection
events (Appendix~\ref{sec:real}). A scan of every run finds candidate events, and the classifier of
Sec.~\ref{sec:classify} labels each as \emph{extended}, \emph{measure}, \emph{data},
\emph{two-fault} or \emph{unresolved} against the empirical null of the same data.

Injections into quiet stretches of these runs validate the classifier (Table~\ref{tab:validation}).
Single-qubit faults never receive the extended label, with 0 of 120 on the simulated chain and none
on the distance-$\geq5$ codes of either generation. Impacts receive it in 93\% of cases on the
chain. Strong or broad impacts (defined in Table~\ref{tab:validation}) receive it in all cases on
the Willow patches and in 82--100\% of cases on the 2022 codes. Weak, sharp impacts can pass for single-qubit
faults, more often on the noisier 2022 data. At amplitude 0.05 and footprint 1.5 qubit spacings,
100\% are extended on Willow and 8--23\% on 2022, so extended counts are lower bounds. Distance-3
patches have only eight checks, too few to tell one footprint from two nearby faults: 92--100\% of
injected impacts there are labeled two-fault, so rates use distance-$\geq5$ codes only.

\begin{table}[!tbp]
\centering
\caption{\textbf{Classifier validation by injection.} Share of 60 injected events of each kind (top)
that receive each label (bottom), on the simulated chain or quiet stretches of real runs. Real-patch
impacts have footprint 3 spacings at amplitude $\geq0.05$ or 1.5 at 0.10, and real-patch faults have
amplitude $\geq0.05$. Chain data faults not labeled data are unresolved, and distance-3 patches label
nearly all impacts two-fault.}
\label{tab:validation}
\footnotesize\setlength{\tabcolsep}{4pt}
\begin{tabular}{@{}lcccc@{}}
\toprule
injected & impact & any fault & measure fault & data fault \\
labeled & extended & extended & measure & data \\
\midrule
$d=29$ chain & 93\% & 0\% & 93\% & 55\% \\
Willow $d=5,7$ & 100\% & 0\% & 97--100\% & 100\% \\
2022 $d=5,25$ & 82--100\% & 0\% & 92--100\% & 83--100\% \\
\addlinespace
Willow $d=3$ & 0--2\% & 0\% & 100\% & 100\% \\
2022 $d=3$ & 0--3\% & 0\% & 88--100\% & 90--95\% \\
\bottomrule
\end{tabular}
\end{table}

\begin{figure*}[!tbp]
\centering
\includegraphics{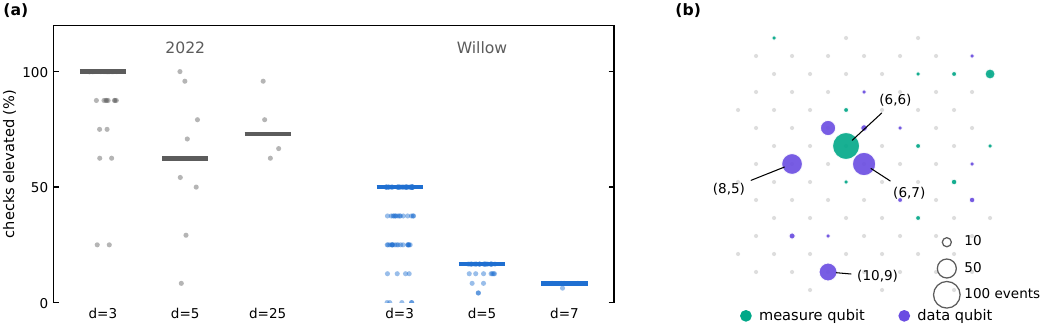}
\caption{\textbf{Willow surface-code events stay local to a few checks, and four outlier qubits drive 78\% of single-qubit faults on the 105-qubit chip.} (a)~Share of a patch's checks
elevated per event, for strong events (scan $z>8$). Bars: medians. 2022: 34, 8 and 4 events at
$d=3$, 5 and 25. Willow, 105-qubit chip: 81, 32 and 5 at $d=3$, 5 and 7. On 2022 hardware events elevate most or all
of a patch, and on Willow they elevate two to four checks whatever the patch size. (b)~Willow
single-qubit faults pooled over all 14 patches on the 105-qubit chip (Google coordinates rotated by
$45^\circ$). Marker area $\propto$ events. Teal: measure qubits. Purple: data qubits. Open circles:
marker-size key. Labeled: measure qubit (6,6) with 104 events and data qubits (6,7), (8,5) and
(10,9) with 77, 61 and 45.}
\label{fig:taxonomy}
\end{figure*}

The two generations look nothing alike (Table~\ref{tab:taxonomy}, Fig.~\ref{fig:taxonomy}a). On the
2022 processors, which lack gap engineering~\cite{mcewen2022}, strong events elevate 60--100\% of a
patch's checks, and 10 of the 12 strong events ($z>8$) on distance-$\geq5$ codes are extended. On Willow, events elevate two to
four checks whatever the patch size, and the 105-qubit surface-code data contain no extended event
among 379 candidates.

Most correlated events on the 105-qubit Willow chip trace back to four outlier qubits. Nearly all
candidates are single-qubit faults, and those four qubits account for 78\% of the 366 single-qubit faults across 420
runs (Fig.~\ref{fig:taxonomy}b). They are measure qubit (6,6), its neighboring data qubit (6,7), and
data qubits (8,5) and (10,9). Each recurs in every patch that contains it, seven, six, four and
five patches respectively. The syndromes thus identify the qubits to recalibrate or avoid, without a
dedicated characterization run.

\begin{table}[!tbp]
\centering
\caption{\textbf{Event classes from syndromes alone.} Candidate events per class. The chain and the
patches use their own rules and scan thresholds, $z\geq8$ and $z>5$ (Sec.~\ref{sec:classify}), and a
dash marks a class the chain rule lacks. Distance 3 cannot separate an impact from two faults.
Extended counts are lower bounds on the noisier 2022 data.}
\label{tab:taxonomy}
\footnotesize\setlength{\tabcolsep}{2.5pt}
\begin{tabular}{@{}lrrrrr@{}}
\toprule
 & \multicolumn{2}{c}{2022} & \multicolumn{2}{c}{Willow, 105 qubits} & Willow \\
\cmidrule(lr){2-3}\cmidrule(lr){4-5}\cmidrule(lr){6-6}
 & $d=3$ & $d\geq5$ & $d=3$ & $d\geq5$ & $d=29$ \\
\midrule
cycles & $6.8\times10^7$ & $4.2\times10^7$ & $1.5\times10^9$ & $8.5\times10^8$ & $2\times10^{10}$ \\
\midrule
extended & 1 & 10 & 0 & 0 & 23 (6 large) \\
measure & 3 & 1 & 53 & 79 & 9 \\
data & 3 & 1 & 99 & 135 & 11 \\
two-fault & 32 & 1 & 0 & 13 & -- \\
unresolved & 0 & 0 & 0 & 0 & 5 \\
\bottomrule
\end{tabular}
\end{table}

Two rates measure the drop between generations, and they cover different bursts
(Table~\ref{tab:rates}). The first counts every extended event. Extended bursts are about
$210\times$ rarer per cycle in the Willow distance-29 repetition code than in the 2022 codes of
distance $\geq5$, and $240\times$ rarer per qubit-cycle. This drop is in the rate of bursts
detectable in the syndromes, not in the impact flux. It is not a sensitivity artifact, because on
its lower background the classifier detects weak impacts better on Willow than on 2022 data. The
two datasets also differ in shot length and scan, with runs of 25--50-cycle shots against single
1000-cycle shots. Rates are per cycle because the releases give no wall-clock times, so any
difference in dead time between shots enters the ratio. The second rate compares the 2022 codes with the 105-qubit Willow chip on one physical scale. It counts
events that raise half of a patch's checks by at least $0.035$ per cycle, which selects bursts that
last tens of shots, as on the 2022 processors. The 2022 codes hold 10 such events and the 105-qubit
chip none where 204 are expected, so the drop is at least $45\times$ (two-sided 95\%, exact
conditional Poisson test). The 105-qubit counting windows are not built for millisecond events, so
this bound neither confirms nor contradicts the distance-29 rate (Appendix~\ref{sec:rates}).

\begin{table}[!tbp]
\centering
\caption{\textbf{Extended events across generations} on codes of distance $\geq5$, with exact
two-sided 95\% Poisson intervals. The ratios count either every extended event or only events
above a common threshold, at least half of a patch's checks raised by $\geq0.035$ per cycle
(Appendix~\ref{sec:rates}). The ten 2022 events pass both.}
\label{tab:rates}
\footnotesize\setlength{\tabcolsep}{3pt}
\begin{tabular}{@{}llrrr@{}}
\toprule
dataset & counted & cycles & events & per $10^9$ cycles \\
\midrule
2022 & both & $4.2\times10^7$ & 10 & 240 (115--440) \\
Willow, $d=29$ & extended & $2\times10^{10}$ & 23 & 1.15 (0.73--1.7) \\
Willow, 105 qubits & threshold & $8.5\times10^8$ & 0 & $<4.3$ \\
\midrule
\multicolumn{4}{@{}l}{2022 vs Willow, $d=29$ (extended)} & $210\times$ (88--455) \\
\multicolumn{4}{@{}l}{2022 vs Willow, 105 qubits (threshold)} & $\geq45\times$ \\
\bottomrule
\end{tabular}
\end{table}

\subsection{Rare correlated events in a distance-29 repetition code}
\label{sec:hourly}

\begin{figure*}[!tbp]
\centering
\includegraphics{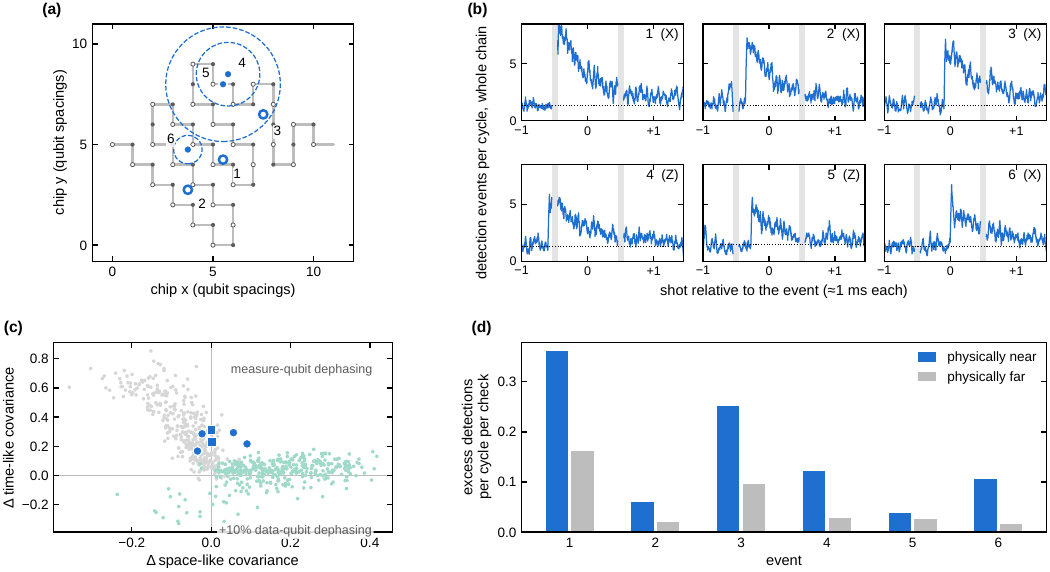}
\caption{\textbf{Syndromes isolate the hourly distance-29 bursts and reveal chip-plane spread, millisecond decay and measurement-type errors.}
Events 1--6 are ordered by significance ($X$ or $Z$ basis). (a)~Fitted centers along the folded
chain (open circles: data qubits, filled: measure qubits). Filled markers with dashed calibrated
68\% regions mark the three localized events, and open markers mark the three broad events
(calibrated 68\% radius $>7$ qubit spacings). (b)~Chain-summed detection events per cycle
(25-cycle mean) across the shot before, during and after each event (dotted: baseline, gray:
inter-shot gaps). (c)~Detrended excess covariance per cycle in the 300 cycles after onset
(Appendix~\ref{sec:deltaf}) for real $X$-basis (circles) and $Z$-basis (squares) events versus
simulated frequency-shift bursts under measure-qubit dephasing alone (gray) or with 10\%
data-qubit dephasing (green). (d)~Excess on checks far along the chain but physically close to the
hottest check versus checks far in both senses.}
\label{fig:hourly}
\end{figure*}

The syndromes isolate the population of events implicated in the error floor of the Willow
distance-29 repetition code. The code's logical error floor has been attributed to rare correlated
events, about one per hour~\cite{google2024below,kurilovich2026}. A scan of all $2\times10^7$ shots of
the released data finds six large events ($\geq17\sigma$), one per $3.3\times10^9$ cycles, which
matches that rate (Fig.~\ref{fig:hourly}). None of the six causes a logical failure in these shots,
so their link to the error floor rests on that rate and attribution. The end of this section explains
why. Reference~\cite{google2024below} also reported that these bursts decay in about
400--700~$\mu$s and group spatially on the chip rather than along the chain. What the syndromes add
is a measurement of each event. Four switch on abruptly inside a shot and two near the end of the preceding shot. All six then
decay smoothly over $0.2$--$1.1$~ms, across shot boundaries, as a relaxing substrate would, and none
switches on and off like a two-level-system defect.

The events extend in the plane of the chip, not along the code, which quantifies the spatial
grouping seen in Ref.~\cite{google2024below}. The chain folds back and forth
across the chip, so checks far apart along it can be physical neighbors. In all six events, such
checks near the hottest one rise $1.5$--$7\times$ more than checks that are far in both senses
(Fig.~\ref{fig:hourly}d). This rules out crosstalk along the chain and single-qubit faults.

Three of the six events are localized. A one-dimensional chain samples the plane sparsely, so we
calibrate its position uncertainty by injection. We inject 1500 events with known positions into
quiet shots of the same data and fit them identically to the real events. The injections deliberately
include unmodeled physics: per-qubit response spread, 3:1 anisotropy and phase wrapping. On these
injections the median position error is $0.3$--$2.0$ qubit spacings. The three localized real
events have calibrated 68\% uncertainty regions whose largest distance from the best fit is $0.7$, $1.6$ and $2.9$ qubit spacings
(Fig.~\ref{fig:hourly}a, Appendix~\ref{sec:regions}). The other three are too broad for the chain, and the largest covers nearly
the whole chip. A jackknife shows that no single check drives a position. Leaving out any one check,
or any two adjacent checks, never moves a center outside its region.

The excess detection events are measurement errors, with flips in both directions. After the decay
is removed, the covariance of each check with itself one cycle later rises, while the same-cycle
covariance of neighboring checks does not (Fig.~\ref{fig:hourly}c). This is the signature of
measurement errors, in which the outcome of a measure qubit flips but the state of the data does
not. The raw measurement outcomes also give their direction. A single-cycle deviation of a measure
qubit's outcome from the cycles before and after is either 1$\to$0 or 0$\to$1. In quiet shots,
1$\to$0 deviations are $1.7\times$ more common than 0$\to$1, as expected from $T_1$ decay during readout.
During the events the excess runs in both directions in all six. The ratio of excess 1$\to$0 to
0$\to$1 deviations is $0.79$--$1.40$ (mean $0.94$). Five of the six per-event 95\% intervals contain
1, and the sixth ($0.62$--$0.98$) leans toward 0$\to$1, against decay. Pooled, the ratio is $1.07$ in
the hottest checks and $0.99$ in the weakly hit ones. Decay would leave no 0$\to$1 excess at all. Simulations of the other candidate mechanisms on one qubit of a surface-code circuit with
the same gate structure rule them out (Appendix~\ref{sec:mech}). Data-qubit errors give space-like correlations, measure-qubit
leakage gives only 0$\to$1 flips with a lag-2 correlation, and CZ-gate detuning adds a space-like
part.

We attribute the events to impacts that shift qubit frequencies, the effect expected on
gap-engineered qubits~\cite{kurilovich2026}. An impact shifts the frequencies of the qubits around it
for about a millisecond. A measure qubit spends $74$~ns in superposition between its two Hadamard
gates, so it acquires a phase and its outcome flips in either direction and in both memory bases.
This is why two of the six events appear in the $Z$-basis runs, where data-qubit phase errors
would be invisible. Dynamical decoupling~\cite{viola1998} protects the data qubits. They idle about 13 times
longer per cycle than this window, so even a small part of their phase escaping decoupling leaves a
clear space-like signature. A simulation of this mechanism on the real layout reproduces the fingerprint. All six
real events fall within the cloud of simulated measure-qubit dephasing and outside the cloud
obtained when even 10\% of the data qubits' idle phase escapes decoupling (Fig.~\ref{fig:hourly}c).
For the four $X$-basis events, in which data-qubit phase errors would be visible, this constrains
the device's decoupling within the model, without a monitor qubit.

A frequency shift also moves the dispersive readout~\cite{blais2021}, and symmetric readout misassignment has the
same syndrome and raw-outcome signature as dephasing. The two are not exclusive, and only the phase
wrapping of a strong shift would separate them. They may well act together. Dephasing alone would
need a phase of about $0.5$--$1\pi$ in the $74$~ns window, at or above the largest shifts reported
for this device~\cite{kurilovich2026}. The events are therefore consistent with dephasing, symmetric
readout errors or both.

Measurement errors alone do not flip the repetition code's logical observable. They cause a
logical failure only when dense enough for the decoder to misread them as data errors, which none of
the six does in these data. Logical-failure counts register only events dense enough to mislead the
decoder. The syndromes record every event, capturing where it occurs, how it evolves and which errors it
causes.

The 17 weaker extended events of the distance-29 code behave like the six large ones. They reach
$8$--$15\sigma$, arrive about three times per hour and elevate fewer checks, $11$--$32\%$ against
$32$--$71\%$. In 15 of the 16 where both near and far check groups exist, checks physically near
the hottest check rise more than distant ones, and all 17 decay rather than switch on and off. Their
hottest checks fall on 11 different checks, consistent with a uniform spread ($p=0.16$) and unlike a
single recurring faulty qubit (Fig.~\ref{fig:hwsupp}). Their error type is not tested individually
(Appendix~\ref{sec:weak}). The syndromes thus record about four impact-like events per hour in this
code.

\section{Discussion}
\label{sec:discussion}

The syndromes of a running code are a sensor array that needs no added hardware. From public data
alone, they reveal how correlated error bursts changed between two processor generations, pinpoint the
outlier qubits of a chip, and give the position, decay and error type of the rare events implicated
in the error floor of its best code. Each class of located event points to a remedy. A burst that
covers a patch points to the substrate, its phonon traps and its gap
engineering~\cite{mcewen2024gap,iaia2022}. A recurring fault points to one qubit to recalibrate,
reset or avoid. A cluster of located events points to a source on the chip. Calibrated event regions
are also the input that burst-adaptive decoders and radiation-tolerant layouts
assume~\cite{suzuki2022q3de,xu2022,nayak2026,tetrisq2026,baity2026,tan2026}.

The approach has clear limits. A repetition code samples the chip sparsely, so only three of the six
large events can be localized. Real events are overdispersed relative to the binomial model, with
$\chi^2/\mathrm{dof}$ of 5--29. Our position regions are therefore calibrated empirically on
injected events. They cover the truth in 43--88\% of cases (nominal 68\%) depending on the injected
physics, which makes them calibrated uncertainty regions under that ensemble rather than exact
confidence regions. The transport and frequency-shift tests use reduced models, and transport events
are detected less often than model events. On the 105-qubit data the counting windows are fixed in
shots and miss millisecond events, so some single-qubit labels beyond the four recurring outlier
qubits could be short impacts. The event scan of the 105-qubit data assumes that shots are stored in
acquisition order. The release does not state this, but its temporal correlations support it.

Several of these limits should ease as codes grow. Surface codes on Willow-class chips sample the
plane densely, so they should localize events that the distance-29 chain can only detect, and every
added patch adds stations to the array. Ground truth on hardware, from accelerator-delivered
impacts~\cite{mcjunkin2026} or muon coincidences~\cite{li2025,harrington2025}, would test the
locator directly, and larger datasets would allow maps of each qubit's response $\chi$ across the
chip. As processors scale toward fault tolerance, the rare events that set their error floor will be
recorded by the very codes they threaten. Reading those records turns every running code into a
seismometer for its own chip.

\begin{acknowledgments}
We thank Google Quantum AI for releasing the data of Refs.~\cite{google2023suppressing,
google2024below}. The author used Claude (Anthropic), including Claude Opus 5.5, to assist with
writing analysis code and editing the text. The author reviewed the code, checked every reported
number against the analysis outputs, and take full responsibility for the content.
\end{acknowledgments}

\section*{Data and code availability}
All hardware data are public: Zenodo records
6804040 (2022 processors, Ref.~\cite{google2023suppressing}) and 13273331 (Willow generation,
Ref.~\cite{google2024below}). The analysis code and per-event results are available at
\url{https://github.com/nelumbus-cloud/quantum-chip-seismology} under the MIT license.

\appendix

\section{Inference}
\label{sec:inference}

\subsection{Profiling the strength}

The likelihood is strictly concave in the strength $s$, so the strength is profiled out by Newton
steps. For fixed $\bm\theta$, $q_k$ is affine in $s$ below the cap. With $w_k\equiv1$ and $g_k\le1$ the
projection onto $s\le\tfrac12$ keeps every $\pi_k$ below the cap, with $\partial q_k/\partial s =
a_k \equiv (1-2b_k)\,w_k\,g_k$. The score and the observed information are
\begin{equation}
  \begin{aligned}
  \frac{\partial \ell}{\partial s} &= \sum_k a_k\!\left[\frac{e_k}{q_k}-\frac{1-e_k}{1-q_k}\right],\\
  \frac{\partial^2 \ell}{\partial s^2} &= -\sum_k a_k^2\!\left[\frac{e_k}{q_k^2}+\frac{1-e_k}{(1-q_k)^2}\right] < 0 .
  \end{aligned}
  \label{eq:newton}
\end{equation}
Projected Newton steps $s \leftarrow \Pi_{[0,1/2]}\big(s - \ell'/\ell''\big)$, started at
$s=0.05$ and vectorized over all grid points, converge in 12--15 iterations. In the binomial form of
Eq.~\eqref{eq:binom} the same steps apply with $e_k\to K_j$ and $1-e_k\to N_j-K_j$.

\subsection{Search}

The search runs in two passes. The coarse pass covers the whole substrate in steps of one qubit
spacing, every onset cycle and footprint lengths $\lambda\in\{1.5,3,6\}$ qubit spacings. The fine
pass uses a grid of $0.25$ qubit spacings within one coarse step of the coarse optimum, the onset
within one cycle and the selected $\lambda$. The array experiments use coarse steps of $1.5$ qubit
spacings and 2 cycles, which is about
$4\times$ faster. The search region extends one patch width beyond a single patch, or to the chip
margin for an array. The null term after onset uses the same site averaging as
Eq.~\eqref{eq:binom}, so $\Lambda$ stays consistent. The per-site counts also allow a streaming
implementation, in which each check accumulates its detection events after onset and a matched
filter reads the accumulators.

\subsection{Precision}
\label{sec:crbscale}

The Fisher information~\eqref{eq:fisher} follows from $\mathrm{Var}\,K_j = N_j q_j(1-q_j)$ and
$\partial_\vartheta \mathbb{E}K_j = N_j\,\partial_\vartheta q_j$, with gradients by central
differences. Taking the position block of the inverse profiles out the strength and footprint. The
bound uses $N_j(t_0)$ at the true onset, so it treats the onset as known.

\begin{figure*}[!tbp]
\centering
\includegraphics{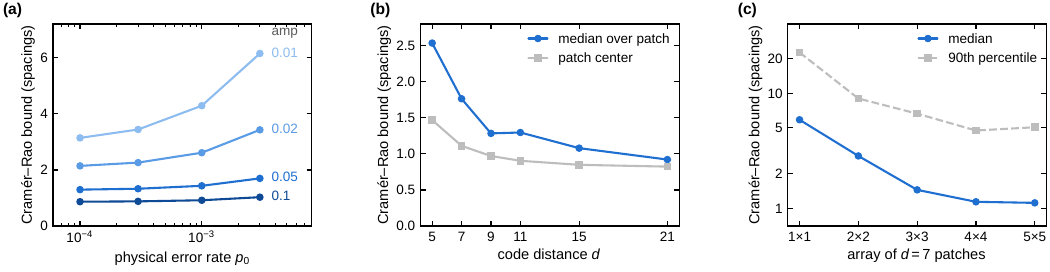}
\caption{\textbf{Cram\'er--Rao bound on the position.} (a)~Against the physical error rate, for a
distance-11 patch with impacts uniform over the patch and 10 cycles after onset, at four impact
amplitudes. (b)~Against code distance at $p_0=10^{-3}$ and amplitude 0.05, for an impact at the patch
center and as the median over the patch. (c)~Against the size of an array of distance-7 patches,
for impacts uniform over the array and its margin, as the median and 90th percentile over
positions.}
\label{fig:crb}
\end{figure*}

The Cram\'er--Rao bound shows where an array gains its precision (Fig.~\ref{fig:crb}). Strong
events are located to about one qubit spacing at any background, and weak events gain most from a
quieter chip (Fig.~\ref{fig:crb}a). Within one patch the bound improves with distance, more at the
patch edge than at its center (Fig.~\ref{fig:crb}b). Across a chip, adding patches pulls the median
bound from $5.9$ qubit spacings for one patch to $1.4$ for $3\times3$, and it levels off at about
$1.1$ beyond $4\times4$ (Fig.~\ref{fig:crb}c).

\subsection{Sandwich precision}

The sandwich precision is estimated from $M=200$ circuit-level shots per impact position. The
pseudo-true strength $s^\star$ comes from the pooled fit with position and $\lambda$ at their true
values. The per-shot scores are central differences at $\bm\vartheta^\star$, and their sample
covariance is $\bm J$. The true $\lambda$ lies on the search grid, and the bias inside the array is at
most $0.17$ qubit spacings, so $\bm\vartheta^\star$ is close to the truth there. Outside the array
the estimator is pulled inward. For $\bm H$ we use both the model Fisher information at
$\bm\vartheta^\star$ and the mean observed Hessian $-\overline{\nabla^2\ell_m}$ over the same
shots, which stays valid under misspecification. The ratio $\operatorname{tr}\bm
V_{\bm r_0}/\operatorname{tr}\bm C_{\bm r_0}$ is the variance inflation due to detector
correlations.

The locator runs on the same shots with the onset free, which makes the comparison conservative.
We compare RMS with RMS throughout. For a two-dimensional Gaussian error the median radial error is
$0.83$ times the RMS radial error. For the five positions inside the array the observed-Hessian
precision is $0.79$--$0.96$ qubit spacings, against $0.73$--$0.85$ from the model Fisher
information. The achieved RMS error is $1.07$--$1.28$ times the observed-Hessian precision and
$1.17$--$1.38$ times the model-Fisher precision. This is the asymptotic precision of this
estimator, not a fundamental limit. Outside the array the inward bias of $1.1$ qubit spacings makes
the observed Hessian ill-conditioned, and there we quote the model-Fisher value only.

\subsection{Baselines and cost}
\label{sec:baselines}

Two simple estimators serve as baselines for the array study of Fig.~\ref{fig:accuracy}b. Both use
the joint syndrome of all nine patches, on the same 300 impacts and 200 null chips with the same
seeds. The \emph{loudest check} is the site with the largest excess count over its expected
background. The \emph{excess-weighted centroid} averages the positions of the sites more than three
Poisson standard deviations above background, weighted by their excess. On the events the locator
detects, the loudest check has a median error of $3.9$ qubit spacings (90th percentile $16$), the
centroid $6.1$ ($12.6$) and the locator $1.4$ ($3.8$). The locator is closer than the loudest check
on 84\% of events. Used as a detector, with a threshold at the 99th percentile of the largest site
excess on null chips, the loudest check finds 38\% of impacts, against 91\% for the locator.

The transport comparison of Fig.~\ref{fig:robust}a uses a single-shot version of the centroid of
Ref.~\cite{vallero2025}. It takes the detection-event rate of each check over the shot, keeps the
checks whose rate exceeds $1/(T+1)$, and weights their positions by the squared rate.

Single-qubit faults rarely trigger the impact detector. We inject on one qubit of the $3\times3$
chip either a leakage-like fault, which decays over about five cycles, or a persistent fault of a
two-level-system defect, at error probability $0.05$ or $0.2$ per cycle and 100 shots each. The
generalized likelihood ratio exceeds its 1\% false-alarm threshold in 1--10\% of these shots.

The computational overhead is low. On a $3\times3$ chip of distance-7 patches (432 checks), updating the per-check
counts takes $4.2~\mu$s per cycle on one core in NumPy. The full inversion over position, onset,
strength and footprint takes a median of $2.5$~min per event on one core.

\subsection{Classifier rules}
\label{sec:classrules}

Each check is compared with its own quiet behavior over an event window $W$. The window spans 300
cycles on the chain and 200 shots after onset on patches. On patches the empirical null draws 200
random quiet windows per run. On the chain it uses the spread of the rate from shot to shot over
quiet shots within $\pm2000$ shots, scaled to the window length. On the chain a check must also have
$\delta_j>0.01$ to count as elevated. On the chain both covariance features are computed after a
31-cycle moving average is removed from each check.

On the chain an event is unresolved when no check is elevated, and otherwise single-qubit when
the excess concentrates on one qubit. The
\emph{concentration} is the share of the clearly raised excess ($z_j>2$) carried by $h$ and its
strongest partner through a data qubit. An event is single-qubit when the concentration is at least
$0.6$, or when no check beyond $h$ and that partner is elevated. It is chip-wide when at least 90\%
of checks are elevated, and extended otherwise. A single-qubit event is a measure fault when the
time-like feature exceeds the space-like one at the strongest partner, and a data fault otherwise.

On patches the rule counts the elevated checks a culprit cannot explain. The hottest check has
the largest $z_j$. Its time-like feature is compared with the space-like feature of each adjacent
data qubit, the mean excess same-cycle covariance with that qubit's other checks. The culprit is the
measure qubit when the time-like feature is at least the largest space-like one, and otherwise that
data qubit. A measure qubit reaches the
checks within Manhattan distance 2 through its entangling gates, and a data qubit the checks within
distance 1. These checks form the culprit's neighborhood. Elevated checks outside it form the
residual. An event is single-qubit when the residual holds at most one check, and two-fault when one
further single qubit absorbs a residual of two or more. It is extended when at least three residual
checks remain unexplained, and unresolved when two residual checks remain that no second qubit
absorbs, which did not occur on any hardware patch. On distance-3 patches the two neighborhoods of a two-fault event cover
all eight checks, so strong impacts there receive the two-fault label.

\section{Forward models}
\label{sec:models}

\subsection{Transport}
\label{sec:pde}

The transport model generates bursts from phonon and quasiparticle physics instead of
Eq.~\eqref{eq:forward}. It runs on a 2D grid with a step of $0.25$ qubit spacings and reflecting edges.
Athermal phonons spread and down-convert within about one cycle, so we treat them as quasi-static.
They obey screened diffusion with an absorption $\gamma_{\rm abs}(\bm r)$ that varies in space (the
trap stripes) and an optional anisotropy $D_x\neq D_y$,
\begin{equation}
  D_x\partial_x^2u + D_y\partial_y^2u - \big(\gamma_{\rm esc}+\gamma_{\rm abs}(\bm r)\big)\,u
  = -E\,\delta(\bm r-\bm r_0).
  \label{eq:phonon}
\end{equation}
We solve Eq.~\eqref{eq:phonon} by sparse LU factorization. Its free-space footprint length is
$\sqrt{D/\gamma_{\rm esc}}$. A Rothwarf--Taylor-type equation~\cite{rothwarf1967} then evolves the quasiparticle
density $x$ from $x(\bm r,t_0)=\eta\,u(\bm r)$, integrated explicitly over cycles,
\begin{equation}
  \partial_t x = D_{\rm qp}\nabla^2 x - r_{\rm rec}\,x^2 - s_{\rm trap}(\bm r)\,x .
  \label{eq:qp}
\end{equation}
The quasiparticles cause relaxation-type errors. With $p_q(t)=\min(\tfrac12, c\,x(\bm r_q,t))$,
every qubit $q$ receives after each cycle the $Z$-biased Pauli channel of amplitude damping plus
dephasing,
\begin{equation}
  (p_X,p_Y,p_Z) = \big(p_q/4,\ p_q/4,\ p_q/2\big),
  \label{eq:t1}
\end{equation}
and each measure qubit an extra readout flip with probability $p_q/2$.

This model departs from the inverted family in four ways. Absorbing traps shadow the transport
instead of acting as local gains. Anisotropy breaks radial symmetry. Recombination flattens the
core and gives tails that are not exponential. The errors are relaxation-type and $Z$-biased, not
depolarizing. The uniform, isotropic variant still produces a radial footprint that falls
monotonically, so the trap and anisotropic variants are the informative tests.

\subsection{Frequency shift}
\label{sec:deltaf}

On gap-engineered qubits an impact mainly lowers qubit frequencies for about a millisecond, which
causes phase errors rather than relaxation~\cite{kurilovich2026}. We model the shift as
\begin{equation}
  \delta f(\bm r,t) = \frac{\delta f_0}{1+(|\bm r-\bm r_0|/\lambda)^2}\;
  \frac{\mathbf{1}[t\ge t_0]}{1+(t-t_0)/t_{\rm rec}} ,
  \label{eq:deltaf}
\end{equation}
with $t_{\rm rec}=250$ cycles. In the Willow repetition-code circuit a measure qubit is in
superposition for $T_H=74$~ns between its two Hadamard gates. It acquires a phase
$\phi=2\pi\,\delta f\,T_H$, and its outcome flips with probability
\begin{equation}
  p_{\rm m}(\bm r,t)=\sin^2\!\big(\phi(\bm r,t)/2\big),
  \label{eq:wrap}
\end{equation}
applied as a Pauli-twirled error. The outcome flip peaks at $\phi=\pi$, but a detector fires when
exactly one of two consecutive outcomes flips, with probability $2p_{\rm m}(1-p_{\rm m})=\tfrac12\sin^2\phi$.
The detector rate thus peaks at $\phi=\pi/2$ and vanishes at $\phi=\pi$, so strong events have a dark
core. The simulation combines this flip with the background as the probability of exactly one flip,
with no cap at $\tfrac12$. Events are labeled by the peak phase
$\phi_{\max}$ at the epicenter at onset. The physical range on this device is
$\phi_{\max}\lesssim 3\,\mathrm{MHz}\times74\,\mathrm{ns}\times2\pi\approx0.45\pi$.

Data qubits idle for the rest of the cycle, about $12.8\,T_H$. Dynamical decoupling suppresses
their phase by a factor $\varepsilon$, so they flip with probability $\sin^2(12.8\,\varepsilon\,
\phi/2)$. The case $\varepsilon=0$ is perfect decoupling. It also describes the $Z$ basis, in
which data-qubit phase errors are invisible.

Events are simulated in Stim on the released coordinates of the distance-29 chain, over 400 cycles
with onset at cycle 50, with $\varepsilon\in\{0,0.1\}$. Background data
and measurement flip rates of $0.012$ give a detector rate of $0.047$ per cycle, close to the
observed $0.048$.
Epicenters are uniform over the chain's bounding box. Each event is fitted exactly as the real
events are, with the binomial power-law footprint on per-site counts in the 300 cycles after onset,
backgrounds from null shots, and a grid over position, $\lambda$ and $s$.

The covariance features of Fig.~\ref{fig:hourly}c are computed on detrended detection events, with
a 31-cycle moving average removed per check. The \emph{time-like} feature sums the lag-1 products of
each check with itself. The \emph{space-like} feature sums the same-cycle products of adjacent
checks. Both are taken per cycle, summed over the chain and expressed as an excess over null shots.
As sums over checks they can exceed the range of a single covariance.

\subsection{Mechanism signatures}
\label{sec:mech}

Each candidate mechanism is simulated alone on one qubit, to find which mechanisms the syndromes
and raw outcomes can distinguish. The circuit has the form the device uses. Starting from Stim's
rotated surface-code memory (distance 5, $Z$ basis, 30 cycles), we place every measure qubit between
two Hadamard gates and replace all entangling gates by CZ. The detector error model of the converted
circuit builds, so its detectors remain deterministic. Background noise is uniform, with
depolarizing probability $p=10^{-3}$ after gates and measurement and reset flips. One mechanism at a
time is switched on at rate $Q=0.03$ per cycle, on a central $Z$-type measure qubit, on one of its
data qubits or on the CZ between them, with $4\times10^4$ shots each. The mechanisms are data $X$
errors, data $Z$ errors, relaxation-type data errors, dephasing of the measure qubit between its
Hadamard gates, symmetric readout misassignment, decay during readout, leakage of the measure qubit
(five cycles, read as 1 with probability 0.75) and CZ detuning (the Pauli twirl of a
conditional-phase error).

Five quantities make up a mechanism's signature. Three are covariances of the bulk-cycle detection
events, normalized by the excess firing of the hottest check. The lag-1 self-covariance of that check
is time-like and near $0.5$ for measurement errors. Its largest same-cycle covariance with another
check is space-like and marks data errors. The lag-2 self-covariance marks memory over two or more
cycles. The fourth quantity is the set of check types raised. The fifth is the direction of excess
deviations in the measure qubit's raw outcome, taken from two runs in which its stabilizer reads 0 and
1.

Table~\ref{tab:mech} lists the signatures. Only two mechanisms match the hourly events.

\begin{table}[!tbp]
\centering
\caption{\textbf{Signatures of single-qubit error mechanisms}, simulated one at a time on a
distance-5 surface code in the device's gate form. Time, space and lag 2: excess covariances
normalized by the hottest check's excess firing. Direction: excess deviations of the measure
qubit's raw outcome. Hourly events: signs from Fig.~\ref{fig:hourly}c and the readout direction of
Sec.~\ref{sec:hourly}; n.m., not measured.}
\label{tab:mech}
\footnotesize\setlength{\tabcolsep}{2.5pt}
\begin{tabular}{@{}lcrrrl@{}}
\toprule
mechanism & checks & time & space & lag 2 & direction \\
\midrule
data $X$ & $Z$ & $-0.02$ & $0.94$ & $0.00$ & symmetric \\
data $Z$ & $X$ & $-0.01$ & $0.93$ & $0.00$ & not seen \\
data, relaxation-type & $X$+$Z$ & $-0.02$ & $0.94$ & $0.00$ & symmetric \\
measure-qubit dephasing & $Z$ & $0.42$ & $0.00$ & $0.00$ & symmetric \\
readout misassignment & $Z$ & $0.42$ & $0.00$ & $0.00$ & symmetric \\
decay during readout & $Z$ & $0.52$ & $0.00$ & $0.11$ & $1\to0$ only \\
measure-qubit leakage & $Z$ & $0.29$ & $0.00$ & $0.25$ & $0\to1$ only \\
CZ detuning & $X$+$Z$ & $0.44$ & $0.23$ & $0.00$ & symmetric \\
\midrule
hourly events & -- & $>0$ & $\approx0$ & n.m. & symmetric \\
\bottomrule
\end{tabular}
\end{table}
 Data errors are space-like (normalized covariance
$0.93$--$0.94$) and raise one check type each. Decay during readout gives only $1\to0$ deviations.
Leakage gives only $0\to1$ deviations and a lag-2 correlation of $0.25$. CZ detuning adds a
space-like part of $0.23$ to the time-like one. Dephasing between the Hadamard gates and symmetric
readout misassignment are both purely time-like ($0.42$) and symmetric in direction, as the events
are, and they cannot be distinguished from each other. A coherent shift would separate them, because
the dephasing flip probability wraps with the accumulated phase.

\section{Hardware analysis}
\label{sec:real}

\subsection{Data}

The 2022 data~\cite{google2023suppressing} (Zenodo record 6804040, CC~BY~4.0) hold rotated surface
codes with $d=3,5$ and $T\le25$ (50\,000 shots per run) and a $d=25$ repetition code with $T=50$
(500\,000 shots). Their shots are stored in acquisition order, so a burst appears as a run of
consecutive shots with high activity.

The Willow data~\cite{google2024below} (Zenodo record 13273331, CC~BY~4.0) hold two datasets. The
105-qubit surface codes cover 14 patches ($d=3$, 5, 7), the $X$ and $Z$ bases and 15 cycle counts
from 1 to 250, with 50\,000 shots each. That is 420 runs, $2.1\times10^7$ shots and
$2.4\times10^9$ cycles. The distance-29 repetition code has 100 sequential blocks of $10^5$ shots in
each basis, at 1000 cycles per shot, about $2\times10^{10}$ cycles in all. We stream each block's
detection events from the public archive and reduce them to counts per shot and per check.

The release does not state that the 105-qubit shots are stored in acquisition order. The data keep
temporal structure that a random order would erase. The lag-1 autocorrelation of the count per shot
has a median $z$ of $3.7$ over runs, and in shuffled order the scan finds no event at $z>8$. In the
surface-code data the detectors of the final cycle sit at data-qubit coordinates, so all per-check
statistics use only the measure-qubit checks of bulk cycles.

\subsection{Event finding}

A burst is a run of shots with a high detection-event count. Let $c_m=\sum_k e_{mk}$ be the count
of shot $m$ and $\bar c_m$ its rolling mean over 100 shots. On the patches and the 2022 chain a
candidate is a shot where the robust score $z_m=(\bar c_m-\operatorname{median}\bar
c)/(1.4826\,\mathrm{MAD}(\bar c))$ exceeds $5$, and candidates closer than 2000 shots are merged.
Strong events have $z>8$. On the distance-29 chain, with 1000 cycles per
shot, an event is a shot whose own count exceeds the block's robust baseline by $z\ge8$, and large
events have $z\ge17$. As a control, the same scan runs on every patch run with its shot order
randomly permuted. It finds no event at $z>8$, and at $z>5$ it finds 3 on the 105-qubit Willow data
and 2 on the 2022 data, against 379 and 52 in acquisition order.

\subsection{Classifier injections}

The classifier is validated on injected events with known class (Table~\ref{tab:validation}).
Injections use a decay of 120 shots and 60 events per cell. A \emph{data-qubit fault} is one
Bernoulli error per cycle that flips all checks of that qubit together. A \emph{measurement fault}
is one Bernoulli error per cycle that flips its check in cycles $t$ and $t+1$. An \emph{impact}
combines both kinds of error with power-law footprint probabilities around a random center, with
$\lambda=1.5$ or 3 qubit spacings and peak probability 0.02, 0.05 or 0.10. On the chain the impact
follows the frequency-shift model of Appendix~\ref{sec:deltaf}. The injections test classification
only. Injected events skip the count scan, so the test does not cover impacts too weak to be found.

\subsection{Chip-plane test}

The chip-plane test asks whether an event spreads across the chip or along the chain. For each
distance-29 event it takes the checks at least five positions from the hottest check along the
chain. Those within two qubit spacings of it on the chip form the near group, and those more than
four qubit spacings away the far group. The test compares the mean excess detection rate of the two
groups in the 300 cycles after onset.

\subsection{Position regions}
\label{sec:regions}

The position regions of the real events are calibrated on injected events, because the binomial
model does not describe real bursts well. For each of the six large distance-29 events we profile
the binomial footprint likelihood over $(x_0,y_0)$, maximizing over $\lambda$ and $s$. Real events
are overdispersed, with Pearson $\hat c=\chi^2/\mathrm{dof}$ of 5--29. Quasi-likelihood theory~\cite{wedderburn1974} then
gives nominal regions $\Delta(2\ell)\le2.30\,\hat c$ (68\%) and $5.99\,\hat c$ (95\%). We quote each
region as its largest distance from the best fit.

\begin{figure*}[!tbp]
\centering
\includegraphics{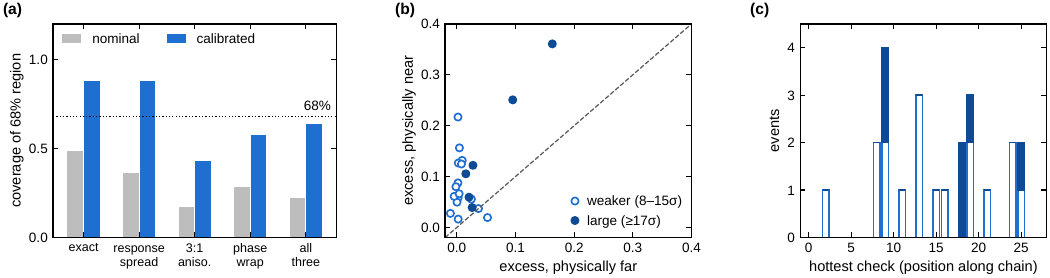}
\caption{\textbf{Supporting analysis of the distance-29 events.} (a)~Share of 300 injected events
per variant whose true position lies in the 68\% region, with the nominal quasi-likelihood threshold
and with the calibrated one. Dotted line: 68\%. (b)~Chip-plane test. Mean excess detection rate of
checks far along the chain but physically near the hottest check, against that of checks far in
both senses. Points above the dashed diagonal spread in the plane of the chip. One weaker event has
no near group and is not shown. (c)~Position along the chain of each event's hottest check, for the
17 weaker events (open) and the six large ones (filled).}
\label{fig:hwsupp}
\end{figure*}

The nominal regions undercover, and calibration repairs most of the gap (Fig.~\ref{fig:hwsupp}a).
We inject 1500 events with known positions onto real burst-free shots of the same data. They are
measurement errors simulated cycle by cycle, so that a detector fires when exactly one of two
consecutive outcomes flips, with a total excess matching the real events
and a footprint $\lambda\in\{1,1.5,2,3\}$. Five variants of the injected physics are used, 300
events each: the exact model, a log-normal per-qubit response with $\sigma=0.5$, a 3:1 anisotropic
footprint, a coherent phase $\phi_0F$ with $\phi_0\in[0.5,1.5]\pi$, whose detector rate
$\tfrac12\sin^2(\phi_0F)$ is dark at a phase of $\pi$, and all three
together. Each injection is fitted exactly as the real events are. Even with the exact footprint the
nominal 68\% region covers the truth in only 49\% of cases. The chain samples the plane sparsely,
the likelihood is far from its asymptotic quadratic form, and the burst decays within the fit
window. The fit model also treats the two detection events of each measurement error as independent.
The calibrated thresholds are the 68th and 95th percentiles of $\Delta(2\ell)/\hat c$ at the
true position, pooled over variants. They are $12.0$ and $54.6$ in place of $2.30$ and $5.99$, and
they cover the truth in 43--88\% (68\%) and 88--100\% (95\%) of cases, depending on the variant.

Two controls test the fitted positions. A jackknife refits each real event with every single check,
and every pair of adjacent checks, left out. A geometry control fits 1000 uniform synthetic events on
the chain coordinates and confirms that the estimator has no attractor at the fitted positions.

\subsection{Rates across generations}
\label{sec:rates}

Rates are per cycle and per qubit-cycle. For every run we take the number of shots from the size of
its detection-event file and the numbers of cycles and qubits from its circuit and metadata. A
run's exposure is its number of shots times its cycles per shot. Its qubit-cycle exposure multiplies
that by all data and measure qubits of the patch. Runs with fewer than three cycles have no bulk
cycle once the first and last are dropped, and are excluded. Distance-3 patches almost never yield
the extended label (Table~\ref{tab:validation}), so extended rates use distance-$\geq5$ exposure
only. That is $4.18\times10^7$ cycles on the 2022 processors (distance 5 and the distance-25 chain)
and $8.52\times10^8$ cycles in the 105-qubit Willow data (distances 5 and 7). The distance-29 chain
contributes $2.0\times10^{10}$ cycles on 57 qubits. Counts carry exact two-sided 95\% Poisson
intervals.

A common physical threshold puts both generations on one scale. The scan statistic is in units of
each run's own noise, so a fixed $z$ selects weaker events on the quieter background of Willow. We
therefore call an event impact-like at amplitude $a$ if at least half of its patch's measure-qubit
checks show a per-cycle excess detection probability of at least $a$ in the 200 shots after onset.
A threshold is usable only above the per-check noise of both datasets. We take that noise as four
times the median per-check null standard deviation of the noisier dataset, because the rule
concerns the median check and four standard deviations is the classifier's own significance cut.
The per-check null standard deviations of the classifier, drawn from quiet windows, have medians
$0.0081$ (2022) and $0.0023$ (Willow), so $a\geq0.0325$. At $a=0.035$ the 2022 data contain 10
impact-like events and the 105-qubit Willow data none.

The bound on the ratio uses a conditional Poisson test. With $n_1$ events in exposure $C_1$ and $n_2$
in $C_2$, conditioning on $N=n_1+n_2$ gives $n_1\sim\mathrm{Binomial}(N,u)$ with
$u=RC_1/(RC_1+C_2)$, where $R$ is the ratio of the two rates. This distribution does not depend
on the unknown rates themselves. For $n_2=0$ the lower two-sided 95\% limit is
$u_\mathrm{lo}=0.025^{1/N}$, so
\begin{equation}
  R_\mathrm{lo}=\frac{u_\mathrm{lo}}{1-u_\mathrm{lo}}\,\frac{C_2}{C_1}.
\end{equation}
With $C_2/C_1=20.4$ this gives $R_\mathrm{lo}=45.7$, $34.8$ and $18.7$ at $a=0.035$, $0.04$ and $0.05$
($N=10$, 8 and 5), quoted as $45$, $34$ and $18$.

The counting pipeline finds bursts equally well on both generations. We inject 2022-like bursts into
quiet stretches of real runs and pass them through the full pipeline of scan, onset, window and
common rule. The injected bursts decay over 140 shots on 2022 data. On Willow they decay over 120 shots, over the
2022 burst length at 1.1~$\mu$s per cycle ($15\,273/T$ shots), or over 1~ms ($\max(1,909/T)$
shots). The counting efficiency is $0.90$--$0.94$ on the 105-qubit Willow data, even if Willow
shots had no dead time between them, against $0.94$ on 2022 data. With these efficiencies the bound
becomes $44$--$46\times$. Rates per cycle absorb any difference in dead time between shots, and
rates per unit time cannot be computed from the releases. The 105-qubit windows are fixed in shots,
with up to 250 cycles per shot, and are not built for millisecond events. Injected impacts lasting
about a millisecond are found by the scan but never pass the common rule, so these data neither
confirm nor contradict the distance-29 rate.

\subsection{Weaker distance-29 events}
\label{sec:weak}

The 17 extended chain events at $8\le z<17$ are compared with the six large ones on the same
quantities (Fig.~\ref{fig:hwsupp}b,c). The chip-plane test is that of the large events, and an event
without checks in both groups is skipped. Near checks exceed far ones in 15 of the 16 weaker events
that can be tested and in all six large ones. Spatial spread is tested with a $\chi^2$ test of the
hottest checks against a uniform distribution over the 28 checks. The hottest checks of the weaker
events fall on 11 different checks, and none is used more than three times ($p=0.16$). The time
profile after onset is fitted with a recombination-type decay and with an on/off boxcar, and the
decay fits better for all 17 weaker and all six large events. Error type is not tested. The raw
coincidence ratios of the weaker events are diluted by their own marginal rates and are not
comparable to the detrended covariances of the large events.

\begin{table*}[t]
\centering
\caption{\textbf{Simulation and injection settings.} Strength is the peak error probability $A$ of
Eq.~\eqref{eq:forward}, a peak phase $\phi_{\max}$ or a fault probability $p$. Log: drawn
log-uniformly. Null shots: burst-free shots or quiet windows that set the detection threshold.
Further details are in Appendix~\ref{sec:params}.}
\label{tab:params}
\footnotesize\setlength{\tabcolsep}{4pt}
\begin{tabular}{@{}lllllrr@{}}
\toprule
study & shown in & system & strength & $\lambda$ (spacings) & events per cell & null shots \\
\midrule
\multicolumn{7}{@{}l}{\emph{Simulated}} \\
locator vs precision & Fig.~\ref{fig:accuracy}a & $3\times3$ chip & 0.1 & 3 & 6 positions $\times$ 200 & -- \\
array localization & Fig.~\ref{fig:accuracy}b & $3\times3$ chip & 0.03--0.3, log & 3 & 300 & 200 \\
recurring source & App.~\ref{sec:population} & $3\times3$ chip & 0.03--0.3, log & 3 & 25--400 & 1000 \\
Cram\'er--Rao scaling & Fig.~\ref{fig:crb} & $d=5$--21, arrays of $d=7$ & 0.01--0.1 & 3 & 60--100 positions & -- \\
transport model & Fig.~\ref{fig:robust}a & $3\times3$ chip & 0.03--0.3, log & $\approx3$ & 240 & 1000 \\
frequency shift & Fig.~\ref{fig:robust}b & $d=29$ chain & $\phi_{\max}=0.25$--$2.5\pi$ & 1.5, 3 & 60 & -- \\
footprint scale & Fig.~\ref{fig:robust}c & $3\times3$ chip & fixed energy, $\propto\lambda^{-2}$ & 0.75--24 & 150 & 1000 \\
single-qubit faults & App.~\ref{sec:baselines} & $3\times3$ chip & $p=0.05$, 0.2 & -- & 100 & 1000 \\
event-aware decoding & Table~\ref{tab:decode} & $d=7$, 11, 15 & 0.02--0.4, log & 3 & 4000 per bin & 1000 \\
classifier, chain & Table~\ref{tab:validation} & $d=29$ chain & $\phi_{\max}$ 0.3--1.5$\pi$, $p\leq0.2$ & 1.5, 3 & 60 & 60 \\
mechanism signatures & Table~\ref{tab:mech} & $d=5$, device form & 0.03 per cycle & -- & 40\,000 & -- \\
\addlinespace
\multicolumn{7}{@{}l}{\emph{Injected into data}} \\
classifier, patches & Table~\ref{tab:validation} & 2022, Willow patches & 0.02, 0.05, 0.10 & 1.5, 3 & 60 & 200 \\
position regions & Fig.~\ref{fig:hwsupp}a & real $d=29$ shots & matched to real events & 1--3 & 300 & -- \\
window check & App.~\ref{sec:rates} & 2022, Willow patches & 0.05, 0.1, 0.2 & 3, 6 & 30 & -- \\
\bottomrule
\end{tabular}
\end{table*}

\section{Uses of a located event}
\label{sec:uses}

\subsection{Event-aware decoding}
\label{sec:decoding}

Each shot is decoded by minimum-weight perfect matching (PyMatching~\cite{pymatching}) with three
detector error models. The \emph{static} model is that of the burst-free circuit. The
\emph{event-aware} model re-inserts the burst of Eq.~\eqref{eq:forward} at the impact located from
the same shot's syndromes, so decoding runs in two passes, locate and then decode. The
\emph{oracle} model uses the true impact and bounds what any location can give. The event-aware
decoder falls back to the static model when $\Lambda\le\Lambda^\star$.

The fitted strength $\hat s$ is in detector units, so we convert it to a physical amplitude
$\hat A=\kappa\hat s$. The factor $\kappa$ is calibrated on 400 separate shots per distance as
$\kappa=\operatorname{median}(A/\hat s)$ over detected impacts inside the decoded patch, giving $0.33$,
$0.36$ and $0.32$ at distances 7, 11 and 15. Impacts are drawn uniformly over the patch and $d/2$
beyond each side.

The decoders are compared on the same shots, so we use the exact McNemar test~\cite{mcnemar1947}. Let $n_{10}$
($n_{01}$) count the shots that only the static (only the event-aware) decoder misdecodes. Under the
null hypothesis $n_{10}\sim\mathrm{Bin}(n_{10}+n_{01},\tfrac12)$. The confirmation run fixed its
primary test in advance, a one-sided test at $\alpha=0.01$ at $d=11$ and $A\ge0.05$. It also reports
a paired-bootstrap interval on the relative reduction in logical error rate. Of the four amplitude
bins, the three above $0.05$ form the test. In the lowest bin, $0.02$--$0.05$, burst failures are too
rare to test: none occur at distances 11 and 15, and the 23\% reduction at distance 7 is not
significant ($p=0.08$).

\subsection{Locating a recurring source}
\label{sec:population}

A recurring source appears as a cluster in the located positions $\{\hat{\bm r}_{0i}\}$ of many
events. We model these positions as a mixture of a uniform background over the substrate area
$|\Omega|$ and one isotropic Gaussian hotspot,
\begin{equation}
  p(\bm r) = \frac{1-w}{|\Omega|} + w\,\mathcal{N}(\bm r;\bm\mu,\sigma^2\bm I_2).
  \label{eq:mixture}
\end{equation}
We fit Eq.~\eqref{eq:mixture} by expectation--maximization~\cite{dempster1977}, initialized at the densest cell of
an $8\times8$ histogram with $\sigma=4$ and $w=0.3$. The E-step computes the responsibilities
$\rho_i = w\,\mathcal{N}_i/(w\,\mathcal{N}_i+(1-w)/|\Omega|)$. The M-step sets
$\bm\mu=\sum_i\rho_i\hat{\bm r}_{0i}/\sum_i\rho_i$,
$\sigma^2=\sum_i\rho_i|\hat{\bm r}_{0i}-\bm\mu|^2/(2\sum_i\rho_i)$ with a floor at $\sigma=0.5$, and
$w=\langle\rho_i\rangle$. The estimate of the source is $\hat{\bm\mu}$. The fit ignores how
detection efficiency and localization covariance vary with position. In simulation 40\% of events come from a source in a gap, spread with $\sigma=1.5$ qubit spacings,
and each event count is resampled five times. A
$3\times3$ array places it within $0.2$--$0.8$ qubit spacings from 25--400 events, where a single
patch misses it by $8$--$9$.

\section{Simulation and injection parameters}
\label{sec:params}

All simulations are circuit-level Stim simulations. Unless stated otherwise, background noise is
uniform with $p_0=10^{-3}$, as depolarizing errors after gates and before cycles plus measurement
and reset flips. Impacts follow Eq.~\eqref{eq:forward} with the power-law footprint and a decay much
longer than a shot, so they act as a step. On the $3\times3$ chip, nine distance-7 patches with
2-spacing gaps and a 3-spacing margin run for 20 cycles, with onset uniform over cycles 2--15.
Detection thresholds sit at a 1\% false-alarm rate on burst-free (null) shots. The locator searches
$\lambda\in\{1.5,3,6\}$ qubit spacings, extended to 0.25--24 for the footprint-scale study.
Table~\ref{tab:params} lists every study. The footprint study scales the amplitude as
$A_0(3/\lambda)^2$, with $A_0$ drawn log-uniformly from 0.05--0.4, so the deposited energy is fixed.
The decoding study has four amplitude bins, with 1000 shots per bin at $d=15$. The classifier
injections into patches use the 2022 codes of distance 3 and 5 ($T=25$) and the distance-25 chain
($T=50$), and the Willow codes of distance 3, 5 and 7 ($T=130$). On the chain the single-qubit
faults have $p=0.03$--$0.2$ (measure qubit) and $0.02$--$0.1$ (data qubit). The window check uses
the 2022 codes of distance 5 ($T=25$) and 25 ($T=50$), and the Willow codes of distance 5 ($T=50$,
130, 250) and 7 ($T=130$, 250).

\bibliography{refs}

\begin{thebibliography}{60}%
\makeatletter
\providecommand \@ifxundefined [1]{%
 \@ifx{#1\undefined}
}%
\providecommand \@ifnum [1]{%
 \ifnum #1\expandafter \@firstoftwo
 \else \expandafter \@secondoftwo
 \fi
}%
\providecommand \@ifx [1]{%
 \ifx #1\expandafter \@firstoftwo
 \else \expandafter \@secondoftwo
 \fi
}%
\providecommand \natexlab [1]{#1}%
\providecommand \enquote  [1]{``#1''}%
\providecommand \bibnamefont  [1]{#1}%
\providecommand \bibfnamefont [1]{#1}%
\providecommand \citenamefont [1]{#1}%
\providecommand \href@noop [0]{\@secondoftwo}%
\providecommand \href [0]{\begingroup \@sanitize@url \@href}%
\providecommand \@href[1]{\@@startlink{#1}\@@href}%
\providecommand \@@href[1]{\endgroup#1\@@endlink}%
\providecommand \@sanitize@url [0]{\catcode `\\12\catcode `\$12\catcode
  `\&12\catcode `\#12\catcode `\^12\catcode `\_12\catcode `\%12\relax}%
\providecommand \@@startlink[1]{}%
\providecommand \@@endlink[0]{}%
\providecommand \url  [0]{\begingroup\@sanitize@url \@url }%
\providecommand \@url [1]{\endgroup\@href {#1}{\urlprefix }}%
\providecommand \urlprefix  [0]{URL }%
\providecommand \Eprint [0]{\href }%
\providecommand \doibase [0]{https://doi.org/}%
\providecommand \selectlanguage [0]{\@gobble}%
\providecommand \bibinfo  [0]{\@secondoftwo}%
\providecommand \bibfield  [0]{\@secondoftwo}%
\providecommand \translation [1]{[#1]}%
\providecommand \BibitemOpen [0]{}%
\providecommand \bibitemStop [0]{}%
\providecommand \bibitemNoStop [0]{.\EOS\space}%
\providecommand \EOS [0]{\spacefactor3000\relax}%
\providecommand \BibitemShut  [1]{\csname bibitem#1\endcsname}%
\let\auto@bib@innerbib\@empty
\bibitem [{\citenamefont {{Google Quantum AI and
  collaborators}}(2025)}]{google2024below}%
  \BibitemOpen
  \bibfield  {author} {\bibinfo {author} {\bibnamefont {{Google Quantum AI and
  collaborators}}},\ }\bibfield  {title} {\bibinfo {title} {Quantum error
  correction below the surface code threshold},\ }\href@noop {} {\bibfield
  {journal} {\bibinfo  {journal} {Nature}\ }\textbf {\bibinfo {volume} {638}},\
  \bibinfo {pages} {920} (\bibinfo {year} {2025})}\BibitemShut {NoStop}%
\bibitem [{\citenamefont {Eickbusch}\ \emph {et~al.}(2026)\citenamefont
  {Eickbusch} \emph {et~al.}}]{eickbusch2026}%
  \BibitemOpen
  \bibfield  {author} {\bibinfo {author} {\bibfnamefont {A.}~\bibnamefont
  {Eickbusch}} \emph {et~al.},\ }\href@noop {} {\bibinfo {title} {Resolving and
  suppressing temporally correlated noise in quantum error correction}}
  (\bibinfo {year} {2026}),\ \Eprint {https://arxiv.org/abs/2611.21578}
  {arXiv:2611.21578} \BibitemShut {NoStop}%
\bibitem [{\citenamefont {Dennis}\ \emph {et~al.}(2002)\citenamefont {Dennis},
  \citenamefont {Kitaev}, \citenamefont {Landahl},\ and\ \citenamefont
  {Preskill}}]{dennis2002}%
  \BibitemOpen
  \bibfield  {author} {\bibinfo {author} {\bibfnamefont {E.}~\bibnamefont
  {Dennis}}, \bibinfo {author} {\bibfnamefont {A.}~\bibnamefont {Kitaev}},
  \bibinfo {author} {\bibfnamefont {A.}~\bibnamefont {Landahl}},\ and\ \bibinfo
  {author} {\bibfnamefont {J.}~\bibnamefont {Preskill}},\ }\bibfield  {title}
  {\bibinfo {title} {Topological quantum memory},\ }\href@noop {} {\bibfield
  {journal} {\bibinfo  {journal} {J. Math. Phys.}\ }\textbf {\bibinfo {volume}
  {43}},\ \bibinfo {pages} {4452} (\bibinfo {year} {2002})}\BibitemShut
  {NoStop}%
\bibitem [{\citenamefont {Fowler}\ \emph {et~al.}(2012)\citenamefont {Fowler},
  \citenamefont {Mariantoni}, \citenamefont {Martinis},\ and\ \citenamefont
  {Cleland}}]{fowler2012}%
  \BibitemOpen
  \bibfield  {author} {\bibinfo {author} {\bibfnamefont {A.~G.}\ \bibnamefont
  {Fowler}}, \bibinfo {author} {\bibfnamefont {M.}~\bibnamefont {Mariantoni}},
  \bibinfo {author} {\bibfnamefont {J.~M.}\ \bibnamefont {Martinis}},\ and\
  \bibinfo {author} {\bibfnamefont {A.~N.}\ \bibnamefont {Cleland}},\
  }\bibfield  {title} {\bibinfo {title} {Surface codes: Towards practical
  large-scale quantum computation},\ }\href@noop {} {\bibfield  {journal}
  {\bibinfo  {journal} {Phys. Rev. A}\ }\textbf {\bibinfo {volume} {86}},\
  \bibinfo {pages} {032324} (\bibinfo {year} {2012})}\BibitemShut {NoStop}%
\bibitem [{\citenamefont {{Google Quantum AI}}(2021)}]{google2021}%
  \BibitemOpen
  \bibfield  {author} {\bibinfo {author} {\bibnamefont {{Google Quantum AI}}},\
  }\bibfield  {title} {\bibinfo {title} {Exponential suppression of bit or
  phase errors with cyclic error correction},\ }\href@noop {} {\bibfield
  {journal} {\bibinfo  {journal} {Nature}\ }\textbf {\bibinfo {volume} {595}},\
  \bibinfo {pages} {383} (\bibinfo {year} {2021})}\BibitemShut {NoStop}%
\bibitem [{\citenamefont {{Google Quantum AI}}(2023)}]{google2023suppressing}%
  \BibitemOpen
  \bibfield  {author} {\bibinfo {author} {\bibnamefont {{Google Quantum AI}}},\
  }\bibfield  {title} {\bibinfo {title} {Suppressing quantum errors by scaling
  a surface code logical qubit},\ }\href@noop {} {\bibfield  {journal}
  {\bibinfo  {journal} {Nature}\ }\textbf {\bibinfo {volume} {614}},\ \bibinfo
  {pages} {676} (\bibinfo {year} {2023})}\BibitemShut {NoStop}%
\bibitem [{\citenamefont {Veps{\"a}l{\"a}inen}\ \emph
  {et~al.}(2020)\citenamefont {Veps{\"a}l{\"a}inen} \emph
  {et~al.}}]{vepsalainen2020}%
  \BibitemOpen
  \bibfield  {author} {\bibinfo {author} {\bibfnamefont {A.~P.}\ \bibnamefont
  {Veps{\"a}l{\"a}inen}} \emph {et~al.},\ }\bibfield  {title} {\bibinfo {title}
  {Impact of ionizing radiation on superconducting qubit coherence},\
  }\href@noop {} {\bibfield  {journal} {\bibinfo  {journal} {Nature}\ }\textbf
  {\bibinfo {volume} {584}},\ \bibinfo {pages} {551} (\bibinfo {year}
  {2020})}\BibitemShut {NoStop}%
\bibitem [{\citenamefont {Cardani}\ \emph {et~al.}(2021)\citenamefont {Cardani}
  \emph {et~al.}}]{cardani2021}%
  \BibitemOpen
  \bibfield  {author} {\bibinfo {author} {\bibfnamefont {L.}~\bibnamefont
  {Cardani}} \emph {et~al.},\ }\bibfield  {title} {\bibinfo {title} {Reducing
  the impact of radioactivity on quantum circuits in a deep-underground
  facility},\ }\href@noop {} {\bibfield  {journal} {\bibinfo  {journal} {Nat.
  Commun.}\ }\textbf {\bibinfo {volume} {12}},\ \bibinfo {pages} {2733}
  (\bibinfo {year} {2021})}\BibitemShut {NoStop}%
\bibitem [{\citenamefont {Martinis}(2021)}]{martinis2021}%
  \BibitemOpen
  \bibfield  {author} {\bibinfo {author} {\bibfnamefont {J.~M.}\ \bibnamefont
  {Martinis}},\ }\bibfield  {title} {\bibinfo {title} {Saving superconducting
  quantum processors from decay and correlated errors generated by gamma and
  cosmic rays},\ }\href@noop {} {\bibfield  {journal} {\bibinfo  {journal} {npj
  Quantum Inf.}\ }\textbf {\bibinfo {volume} {7}},\ \bibinfo {pages} {90}
  (\bibinfo {year} {2021})}\BibitemShut {NoStop}%
\bibitem [{\citenamefont {Wilen}\ \emph {et~al.}(2021)\citenamefont {Wilen}
  \emph {et~al.}}]{wilen2021}%
  \BibitemOpen
  \bibfield  {author} {\bibinfo {author} {\bibfnamefont {C.~D.}\ \bibnamefont
  {Wilen}} \emph {et~al.},\ }\bibfield  {title} {\bibinfo {title} {Correlated
  charge noise and relaxation errors in superconducting qubits},\ }\href@noop
  {} {\bibfield  {journal} {\bibinfo  {journal} {Nature}\ }\textbf {\bibinfo
  {volume} {594}},\ \bibinfo {pages} {369} (\bibinfo {year}
  {2021})}\BibitemShut {NoStop}%
\bibitem [{\citenamefont {McEwen}\ \emph {et~al.}(2022)\citenamefont {McEwen}
  \emph {et~al.}}]{mcewen2022}%
  \BibitemOpen
  \bibfield  {author} {\bibinfo {author} {\bibfnamefont {M.}~\bibnamefont
  {McEwen}} \emph {et~al.},\ }\bibfield  {title} {\bibinfo {title} {Resolving
  catastrophic error bursts from cosmic rays in large arrays of superconducting
  qubits},\ }\href@noop {} {\bibfield  {journal} {\bibinfo  {journal} {Nat.
  Phys.}\ }\textbf {\bibinfo {volume} {18}},\ \bibinfo {pages} {107} (\bibinfo
  {year} {2022})}\BibitemShut {NoStop}%
\bibitem [{\citenamefont {Varbanov}\ \emph {et~al.}(2020)\citenamefont
  {Varbanov} \emph {et~al.}}]{varbanov2020}%
  \BibitemOpen
  \bibfield  {author} {\bibinfo {author} {\bibfnamefont {B.~M.}\ \bibnamefont
  {Varbanov}} \emph {et~al.},\ }\bibfield  {title} {\bibinfo {title} {Leakage
  detection for a transmon-based surface code},\ }\href@noop {} {\bibfield
  {journal} {\bibinfo  {journal} {npj Quantum Inf.}\ }\textbf {\bibinfo
  {volume} {6}},\ \bibinfo {pages} {102} (\bibinfo {year} {2020})}\BibitemShut
  {NoStop}%
\bibitem [{\citenamefont {McEwen}\ \emph {et~al.}(2021)\citenamefont {McEwen}
  \emph {et~al.}}]{mcewen2021leak}%
  \BibitemOpen
  \bibfield  {author} {\bibinfo {author} {\bibfnamefont {M.}~\bibnamefont
  {McEwen}} \emph {et~al.},\ }\bibfield  {title} {\bibinfo {title} {Removing
  leakage-induced correlated errors in superconducting quantum error
  correction},\ }\href@noop {} {\bibfield  {journal} {\bibinfo  {journal} {Nat.
  Commun.}\ }\textbf {\bibinfo {volume} {12}},\ \bibinfo {pages} {1761}
  (\bibinfo {year} {2021})}\BibitemShut {NoStop}%
\bibitem [{\citenamefont {Miao}\ \emph {et~al.}(2023)\citenamefont {Miao} \emph
  {et~al.}}]{miao2023}%
  \BibitemOpen
  \bibfield  {author} {\bibinfo {author} {\bibfnamefont {K.~C.}\ \bibnamefont
  {Miao}} \emph {et~al.},\ }\bibfield  {title} {\bibinfo {title} {Overcoming
  leakage in quantum error correction},\ }\href@noop {} {\bibfield  {journal}
  {\bibinfo  {journal} {Nat. Phys.}\ }\textbf {\bibinfo {volume} {19}},\
  \bibinfo {pages} {1780} (\bibinfo {year} {2023})}\BibitemShut {NoStop}%
\bibitem [{\citenamefont {Kurilovich}\ \emph {et~al.}(2026)\citenamefont
  {Kurilovich} \emph {et~al.}}]{kurilovich2026}%
  \BibitemOpen
  \bibfield  {author} {\bibinfo {author} {\bibfnamefont {V.~D.}\ \bibnamefont
  {Kurilovich}} \emph {et~al.},\ }\bibfield  {title} {\bibinfo {title}
  {Correlated phase error bursts in a gap-engineered superconducting qubit
  array},\ }\href@noop {} {\bibfield  {journal} {\bibinfo  {journal} {Phys.
  Rev. X}\ }\textbf {\bibinfo {volume} {16}},\ \bibinfo {pages} {021025}
  (\bibinfo {year} {2026})},\ \Eprint {https://arxiv.org/abs/2506.18228}
  {arXiv:2506.18228} \BibitemShut {NoStop}%
\bibitem [{\citenamefont {Celi}\ \emph {et~al.}(2026)\citenamefont {Celi} \emph
  {et~al.}}]{celi2026}%
  \BibitemOpen
  \bibfield  {author} {\bibinfo {author} {\bibfnamefont {E.}~\bibnamefont
  {Celi}} \emph {et~al.},\ }\href@noop {} {\bibinfo {title} {Measuring
  quasiparticle dynamics for particle impact reconstruction in a
  superconducting qubit chip}} (\bibinfo {year} {2026}),\ \Eprint
  {https://arxiv.org/abs/2604.13176} {arXiv:2604.13176} \BibitemShut {NoStop}%
\bibitem [{\citenamefont {Valenti}\ \emph {et~al.}(2026)\citenamefont {Valenti}
  \emph {et~al.}}]{valenti2026}%
  \BibitemOpen
  \bibfield  {author} {\bibinfo {author} {\bibfnamefont {F.}~\bibnamefont
  {Valenti}} \emph {et~al.},\ }\bibfield  {title} {\bibinfo {title}
  {Seismometry of radiation-induced quasiparticle bursts in superconducting
  devices},\ }\href@noop {} {\bibfield  {journal} {\bibinfo  {journal} {Phys.
  Rev. B}\ }\textbf {\bibinfo {volume} {113}},\ \bibinfo {pages} {174504}
  (\bibinfo {year} {2026})}\BibitemShut {NoStop}%
\bibitem [{\citenamefont {Harrington}\ \emph {et~al.}(2025)\citenamefont
  {Harrington} \emph {et~al.}}]{harrington2025}%
  \BibitemOpen
  \bibfield  {author} {\bibinfo {author} {\bibfnamefont {P.~M.}\ \bibnamefont
  {Harrington}} \emph {et~al.},\ }\bibfield  {title} {\bibinfo {title}
  {Synchronous detection of cosmic rays and correlated errors in
  superconducting qubit arrays},\ }\href@noop {} {\bibfield  {journal}
  {\bibinfo  {journal} {Nat. Commun.}\ }\textbf {\bibinfo {volume} {16}},\
  \bibinfo {pages} {6428} (\bibinfo {year} {2025})}\BibitemShut {NoStop}%
\bibitem [{\citenamefont {Li}\ \emph {et~al.}(2025)\citenamefont {Li} \emph
  {et~al.}}]{li2025}%
  \BibitemOpen
  \bibfield  {author} {\bibinfo {author} {\bibfnamefont {X.}~\bibnamefont {Li}}
  \emph {et~al.},\ }\bibfield  {title} {\bibinfo {title} {Cosmic-ray-induced
  correlated errors in superconducting qubit array},\ }\href@noop {} {\bibfield
   {journal} {\bibinfo  {journal} {Nat. Commun.}\ }\textbf {\bibinfo {volume}
  {16}},\ \bibinfo {pages} {4677} (\bibinfo {year} {2025})}\BibitemShut
  {NoStop}%
\bibitem [{\citenamefont {Binney}\ \emph {et~al.}(2026)\citenamefont {Binney}
  \emph {et~al.}}]{binney2026}%
  \BibitemOpen
  \bibfield  {author} {\bibinfo {author} {\bibfnamefont {H.~P.}\ \bibnamefont
  {Binney}} \emph {et~al.},\ }\bibfield  {title} {\bibinfo {title}
  {Distinguishing types of correlated errors in superconducting qubits},\
  }\href {https://doi.org/10.1103/j235-47t6} {\bibfield  {journal} {\bibinfo
  {journal} {Phys. Rev. Appl.}\ }\textbf {\bibinfo {volume} {26}},\ \bibinfo
  {pages} {024025} (\bibinfo {year} {2026})}\BibitemShut {NoStop}%
\bibitem [{\citenamefont {Orrell}\ and\ \citenamefont
  {Loer}(2021)}]{orrell2021}%
  \BibitemOpen
  \bibfield  {author} {\bibinfo {author} {\bibfnamefont {J.~L.}\ \bibnamefont
  {Orrell}}\ and\ \bibinfo {author} {\bibfnamefont {B.}~\bibnamefont {Loer}},\
  }\bibfield  {title} {\bibinfo {title} {Sensor-assisted fault mitigation in
  quantum computation},\ }\href@noop {} {\bibfield  {journal} {\bibinfo
  {journal} {Phys. Rev. Appl.}\ }\textbf {\bibinfo {volume} {16}},\ \bibinfo
  {pages} {024025} (\bibinfo {year} {2021})}\BibitemShut {NoStop}%
\bibitem [{\citenamefont {Fink}\ \emph {et~al.}(2024)\citenamefont {Fink} \emph
  {et~al.}}]{fink2024squat}%
  \BibitemOpen
  \bibfield  {author} {\bibinfo {author} {\bibfnamefont {C.~W.}\ \bibnamefont
  {Fink}} \emph {et~al.},\ }\bibfield  {title} {\bibinfo {title}
  {Superconducting quasiparticle-amplifying transmon: A qubit-based sensor for
  {meV}-scale phonons and single terahertz photons},\ }\href@noop {} {\bibfield
   {journal} {\bibinfo  {journal} {Phys. Rev. Appl.}\ }\textbf {\bibinfo
  {volume} {22}},\ \bibinfo {pages} {054009} (\bibinfo {year}
  {2024})}\BibitemShut {NoStop}%
\bibitem [{\citenamefont {Arms}\ \emph {et~al.}(2025)\citenamefont {Arms} \emph
  {et~al.}}]{arms2025}%
  \BibitemOpen
  \bibfield  {author} {\bibinfo {author} {\bibfnamefont {K.~E.}\ \bibnamefont
  {Arms}} \emph {et~al.},\ }\href@noop {} {\bibinfo {title} {Estimating
  detector error models on {Google's} {Willow}}} (\bibinfo {year} {2025}),\
  \Eprint {https://arxiv.org/abs/2512.10814} {arXiv:2512.10814} \BibitemShut
  {NoStop}%
\bibitem [{\citenamefont {Combes}\ \emph {et~al.}(2014)\citenamefont {Combes},
  \citenamefont {Ferrie}, \citenamefont {Cesare}, \citenamefont {Tiersch},
  \citenamefont {Milburn}, \citenamefont {Briegel},\ and\ \citenamefont
  {Caves}}]{combes2014}%
  \BibitemOpen
  \bibfield  {author} {\bibinfo {author} {\bibfnamefont {J.}~\bibnamefont
  {Combes}}, \bibinfo {author} {\bibfnamefont {C.}~\bibnamefont {Ferrie}},
  \bibinfo {author} {\bibfnamefont {C.}~\bibnamefont {Cesare}}, \bibinfo
  {author} {\bibfnamefont {M.}~\bibnamefont {Tiersch}}, \bibinfo {author}
  {\bibfnamefont {G.~J.}\ \bibnamefont {Milburn}}, \bibinfo {author}
  {\bibfnamefont {H.~J.}\ \bibnamefont {Briegel}},\ and\ \bibinfo {author}
  {\bibfnamefont {C.~M.}\ \bibnamefont {Caves}},\ }\href@noop {} {\bibinfo
  {title} {In-situ characterization of quantum devices with error correction}}
  (\bibinfo {year} {2014}),\ \Eprint {https://arxiv.org/abs/1405.5656}
  {arXiv:1405.5656} \BibitemShut {NoStop}%
\bibitem [{\citenamefont {Fowler}\ \emph {et~al.}(2014)\citenamefont {Fowler},
  \citenamefont {Sank}, \citenamefont {Kelly}, \citenamefont {Barends},\ and\
  \citenamefont {Martinis}}]{fowler2014}%
  \BibitemOpen
  \bibfield  {author} {\bibinfo {author} {\bibfnamefont {A.~G.}\ \bibnamefont
  {Fowler}}, \bibinfo {author} {\bibfnamefont {D.}~\bibnamefont {Sank}},
  \bibinfo {author} {\bibfnamefont {J.}~\bibnamefont {Kelly}}, \bibinfo
  {author} {\bibfnamefont {R.}~\bibnamefont {Barends}},\ and\ \bibinfo {author}
  {\bibfnamefont {J.~M.}\ \bibnamefont {Martinis}},\ }\href@noop {} {\bibinfo
  {title} {Scalable extraction of error models from the output of error
  detection circuits}} (\bibinfo {year} {2014}),\ \Eprint
  {https://arxiv.org/abs/1405.1454} {arXiv:1405.1454} \BibitemShut {NoStop}%
\bibitem [{\citenamefont {Kelly}\ \emph {et~al.}(2016)\citenamefont {Kelly}
  \emph {et~al.}}]{kelly2016}%
  \BibitemOpen
  \bibfield  {author} {\bibinfo {author} {\bibfnamefont {J.}~\bibnamefont
  {Kelly}} \emph {et~al.},\ }\bibfield  {title} {\bibinfo {title} {Scalable in
  situ qubit calibration during repetitive error detection},\ }\href@noop {}
  {\bibfield  {journal} {\bibinfo  {journal} {Phys. Rev. A}\ }\textbf {\bibinfo
  {volume} {94}},\ \bibinfo {pages} {032321} (\bibinfo {year}
  {2016})}\BibitemShut {NoStop}%
\bibitem [{\citenamefont {Wagner}\ \emph {et~al.}(2023)\citenamefont {Wagner},
  \citenamefont {Kampermann}, \citenamefont {Bru{\ss}},\ and\ \citenamefont
  {Kliesch}}]{wagner2023}%
  \BibitemOpen
  \bibfield  {author} {\bibinfo {author} {\bibfnamefont {T.}~\bibnamefont
  {Wagner}}, \bibinfo {author} {\bibfnamefont {H.}~\bibnamefont {Kampermann}},
  \bibinfo {author} {\bibfnamefont {D.}~\bibnamefont {Bru{\ss}}},\ and\
  \bibinfo {author} {\bibfnamefont {M.}~\bibnamefont {Kliesch}},\ }\bibfield
  {title} {\bibinfo {title} {Learning logical {Pauli} noise in quantum error
  correction},\ }\href@noop {} {\bibfield  {journal} {\bibinfo  {journal}
  {Phys. Rev. Lett.}\ }\textbf {\bibinfo {volume} {130}},\ \bibinfo {pages}
  {200601} (\bibinfo {year} {2023})}\BibitemShut {NoStop}%
\bibitem [{\citenamefont {Gicev}\ \emph {et~al.}(2024)\citenamefont {Gicev},
  \citenamefont {Hollenberg},\ and\ \citenamefont {Usman}}]{gicev2024}%
  \BibitemOpen
  \bibfield  {author} {\bibinfo {author} {\bibfnamefont {S.}~\bibnamefont
  {Gicev}}, \bibinfo {author} {\bibfnamefont {L.~C.~L.}\ \bibnamefont
  {Hollenberg}},\ and\ \bibinfo {author} {\bibfnamefont {M.}~\bibnamefont
  {Usman}},\ }\bibfield  {title} {\bibinfo {title} {Quantum computer error
  structure probed by quantum error correction syndrome measurements},\
  }\href@noop {} {\bibfield  {journal} {\bibinfo  {journal} {Phys. Rev. Res.}\
  }\textbf {\bibinfo {volume} {6}},\ \bibinfo {pages} {043249} (\bibinfo {year}
  {2024})}\BibitemShut {NoStop}%
\bibitem [{\citenamefont {Takou}\ \emph {et~al.}(2026)\citenamefont {Takou},
  \citenamefont {Benito}, \citenamefont {Vezvaee}, \citenamefont {Lidar},\ and\
  \citenamefont {Brown}}]{takou2026}%
  \BibitemOpen
  \bibfield  {author} {\bibinfo {author} {\bibfnamefont {E.}~\bibnamefont
  {Takou}}, \bibinfo {author} {\bibfnamefont {C.}~\bibnamefont {Benito}},
  \bibinfo {author} {\bibfnamefont {A.}~\bibnamefont {Vezvaee}}, \bibinfo
  {author} {\bibfnamefont {D.~A.}\ \bibnamefont {Lidar}},\ and\ \bibinfo
  {author} {\bibfnamefont {K.~R.}\ \bibnamefont {Brown}},\ }\href@noop {}
  {\bibinfo {title} {Logical error estimation from syndrome data of
  surface-code experiments}} (\bibinfo {year} {2026}),\ \Eprint
  {https://arxiv.org/abs/2606.11496} {arXiv:2606.11496} \BibitemShut {NoStop}%
\bibitem [{\citenamefont {Hoyt}\ \emph {et~al.}(2026)\citenamefont {Hoyt} \emph
  {et~al.}}]{hoyt2026}%
  \BibitemOpen
  \bibfield  {author} {\bibinfo {author} {\bibfnamefont {A.~C.}\ \bibnamefont
  {Hoyt}} \emph {et~al.},\ }\href@noop {} {\bibinfo {title} {Decoder model
  compatibility provides information beyond the logical gap under drifting and
  correlated quantum noise}} (\bibinfo {year} {2026}),\ \Eprint
  {https://arxiv.org/abs/2609.29018} {arXiv:2609.29018} \BibitemShut {NoStop}%
\bibitem [{\citenamefont {Suzuki}\ \emph {et~al.}(2022)\citenamefont {Suzuki}
  \emph {et~al.}}]{suzuki2022q3de}%
  \BibitemOpen
  \bibfield  {author} {\bibinfo {author} {\bibfnamefont {Y.}~\bibnamefont
  {Suzuki}} \emph {et~al.},\ }\bibfield  {title} {\bibinfo {title} {{Q3DE}: A
  fault-tolerant quantum computer architecture for multi-bit burst errors by
  cosmic rays},\ }in\ \href@noop {} {\emph {\bibinfo {booktitle} {2022 55th
  IEEE/ACM International Symposium on Microarchitecture (MICRO)}}}\ (\bibinfo
  {year} {2022})\ pp.\ \bibinfo {pages} {1110--1125}\BibitemShut {NoStop}%
\bibitem [{\citenamefont {Bausch}\ \emph {et~al.}(2024)\citenamefont {Bausch}
  \emph {et~al.}}]{bausch2024}%
  \BibitemOpen
  \bibfield  {author} {\bibinfo {author} {\bibfnamefont {J.}~\bibnamefont
  {Bausch}} \emph {et~al.},\ }\bibfield  {title} {\bibinfo {title} {Learning
  high-accuracy error decoding for quantum processors},\ }\href@noop {}
  {\bibfield  {journal} {\bibinfo  {journal} {Nature}\ }\textbf {\bibinfo
  {volume} {635}},\ \bibinfo {pages} {834} (\bibinfo {year}
  {2024})}\BibitemShut {NoStop}%
\bibitem [{\citenamefont {Nayak}\ \emph {et~al.}(2026)\citenamefont {Nayak}
  \emph {et~al.}}]{nayak2026}%
  \BibitemOpen
  \bibfield  {author} {\bibinfo {author} {\bibfnamefont {A.~K.}\ \bibnamefont
  {Nayak}} \emph {et~al.},\ }\bibfield  {title} {\bibinfo {title} {Iterative
  decoding of stabilizer codes under radiation-induced correlated noise},\ }in\
  \href@noop {} {\emph {\bibinfo {booktitle} {2026 IEEE International Symposium
  on Information Theory (ISIT)}}}\ (\bibinfo {year} {2026})\ \Eprint
  {https://arxiv.org/abs/2603.18231} {arXiv:2603.18231} \BibitemShut {NoStop}%
\bibitem [{\citenamefont {Anderson}(2014)}]{supercdms_pos}%
  \BibitemOpen
  \bibfield  {author} {\bibinfo {author} {\bibfnamefont {A.~J.}\ \bibnamefont
  {Anderson}},\ }\bibfield  {title} {\bibinfo {title} {Phonon-based position
  determination in {SuperCDMS} {iZIP} detectors},\ }\href@noop {} {\bibfield
  {journal} {\bibinfo  {journal} {J. Low Temp. Phys.}\ }\textbf {\bibinfo
  {volume} {176}},\ \bibinfo {pages} {959} (\bibinfo {year}
  {2014})}\BibitemShut {NoStop}%
\bibitem [{\citenamefont {Higgott}\ and\ \citenamefont
  {Gidney}(2025)}]{pymatching}%
  \BibitemOpen
  \bibfield  {author} {\bibinfo {author} {\bibfnamefont {O.}~\bibnamefont
  {Higgott}}\ and\ \bibinfo {author} {\bibfnamefont {C.}~\bibnamefont
  {Gidney}},\ }\bibfield  {title} {\bibinfo {title} {Sparse {Blossom}:
  correcting a million errors per core second with minimum-weight matching},\
  }\href@noop {} {\bibfield  {journal} {\bibinfo  {journal} {Quantum}\ }\textbf
  {\bibinfo {volume} {9}},\ \bibinfo {pages} {1600} (\bibinfo {year}
  {2025})}\BibitemShut {NoStop}%
\bibitem [{\citenamefont {McEwen}\ \emph {et~al.}(2024)\citenamefont {McEwen}
  \emph {et~al.}}]{mcewen2024gap}%
  \BibitemOpen
  \bibfield  {author} {\bibinfo {author} {\bibfnamefont {M.}~\bibnamefont
  {McEwen}} \emph {et~al.},\ }\bibfield  {title} {\bibinfo {title} {Resisting
  high-energy impact events through gap engineering in superconducting qubit
  arrays},\ }\href@noop {} {\bibfield  {journal} {\bibinfo  {journal} {Phys.
  Rev. Lett.}\ }\textbf {\bibinfo {volume} {133}},\ \bibinfo {pages} {240601}
  (\bibinfo {year} {2024})}\BibitemShut {NoStop}%
\bibitem [{\citenamefont {Pinckney}\ \emph {et~al.}(2026)\citenamefont
  {Pinckney} \emph {et~al.}}]{pinckney2026}%
  \BibitemOpen
  \bibfield  {author} {\bibinfo {author} {\bibfnamefont {H.~D.}\ \bibnamefont
  {Pinckney}} \emph {et~al.},\ }\href@noop {} {\bibinfo {title}
  {Characterization of radiation-induced errors in superconducting qubits
  protected with various gap-engineering strategies}} (\bibinfo {year}
  {2026}),\ \Eprint {https://arxiv.org/abs/2603.13460} {arXiv:2603.13460}
  \BibitemShut {NoStop}%
\bibitem [{\citenamefont {Nho}\ \emph {et~al.}(2026)\citenamefont {Nho} \emph
  {et~al.}}]{nho2026}%
  \BibitemOpen
  \bibfield  {author} {\bibinfo {author} {\bibfnamefont {H.}~\bibnamefont
  {Nho}} \emph {et~al.},\ }\bibfield  {title} {\bibinfo {title} {Recovery
  dynamics of a gap-engineered transmon after a quasiparticle burst},\
  }\href@noop {} {\bibfield  {journal} {\bibinfo  {journal} {Phys. Rev. Lett.}\
  }\textbf {\bibinfo {volume} {136}},\ \bibinfo {pages} {050601} (\bibinfo
  {year} {2026})}\BibitemShut {NoStop}%
\bibitem [{\citenamefont {Iaia}\ \emph {et~al.}(2022)\citenamefont {Iaia} \emph
  {et~al.}}]{iaia2022}%
  \BibitemOpen
  \bibfield  {author} {\bibinfo {author} {\bibfnamefont {V.}~\bibnamefont
  {Iaia}} \emph {et~al.},\ }\bibfield  {title} {\bibinfo {title} {Phonon
  downconversion to suppress correlated errors in superconducting qubits},\
  }\href@noop {} {\bibfield  {journal} {\bibinfo  {journal} {Nat. Commun.}\
  }\textbf {\bibinfo {volume} {13}},\ \bibinfo {pages} {6425} (\bibinfo {year}
  {2022})}\BibitemShut {NoStop}%
\bibitem [{\citenamefont {Klimov}\ \emph {et~al.}(2018)\citenamefont {Klimov}
  \emph {et~al.}}]{klimov2018}%
  \BibitemOpen
  \bibfield  {author} {\bibinfo {author} {\bibfnamefont {P.~V.}\ \bibnamefont
  {Klimov}} \emph {et~al.},\ }\bibfield  {title} {\bibinfo {title}
  {Fluctuations of energy-relaxation times in superconducting qubits},\
  }\href@noop {} {\bibfield  {journal} {\bibinfo  {journal} {Phys. Rev. Lett.}\
  }\textbf {\bibinfo {volume} {121}},\ \bibinfo {pages} {090502} (\bibinfo
  {year} {2018})}\BibitemShut {NoStop}%
\bibitem [{\citenamefont {Allen}(1978)}]{allen1978}%
  \BibitemOpen
  \bibfield  {author} {\bibinfo {author} {\bibfnamefont {R.~V.}\ \bibnamefont
  {Allen}},\ }\bibfield  {title} {\bibinfo {title} {Automatic earthquake
  recognition and timing from single traces},\ }\href@noop {} {\bibfield
  {journal} {\bibinfo  {journal} {Bull. Seismol. Soc. Am.}\ }\textbf {\bibinfo
  {volume} {68}},\ \bibinfo {pages} {1521} (\bibinfo {year}
  {1978})}\BibitemShut {NoStop}%
\bibitem [{\citenamefont {Gidney}(2021)}]{stim}%
  \BibitemOpen
  \bibfield  {author} {\bibinfo {author} {\bibfnamefont {C.}~\bibnamefont
  {Gidney}},\ }\bibfield  {title} {\bibinfo {title} {Stim: a fast stabilizer
  circuit simulator},\ }\href@noop {} {\bibfield  {journal} {\bibinfo
  {journal} {Quantum}\ }\textbf {\bibinfo {volume} {5}},\ \bibinfo {pages}
  {497} (\bibinfo {year} {2021})}\BibitemShut {NoStop}%
\bibitem [{\citenamefont {Self}\ and\ \citenamefont {Liang}(1987)}]{self1987}%
  \BibitemOpen
  \bibfield  {author} {\bibinfo {author} {\bibfnamefont {S.~G.}\ \bibnamefont
  {Self}}\ and\ \bibinfo {author} {\bibfnamefont {K.-Y.}\ \bibnamefont
  {Liang}},\ }\bibfield  {title} {\bibinfo {title} {Asymptotic properties of
  maximum likelihood estimators and likelihood ratio tests under nonstandard
  conditions},\ }\href@noop {} {\bibfield  {journal} {\bibinfo  {journal} {J.
  Am. Stat. Assoc.}\ }\textbf {\bibinfo {volume} {82}},\ \bibinfo {pages} {605}
  (\bibinfo {year} {1987})}\BibitemShut {NoStop}%
\bibitem [{\citenamefont {Davies}(1987)}]{davies1987}%
  \BibitemOpen
  \bibfield  {author} {\bibinfo {author} {\bibfnamefont {R.~B.}\ \bibnamefont
  {Davies}},\ }\bibfield  {title} {\bibinfo {title} {Hypothesis testing when a
  nuisance parameter is present only under the alternative},\ }\href@noop {}
  {\bibfield  {journal} {\bibinfo  {journal} {Biometrika}\ }\textbf {\bibinfo
  {volume} {74}},\ \bibinfo {pages} {33} (\bibinfo {year} {1987})}\BibitemShut
  {NoStop}%
\bibitem [{\citenamefont {Lindsay}(1988)}]{lindsay1988}%
  \BibitemOpen
  \bibfield  {author} {\bibinfo {author} {\bibfnamefont {B.~G.}\ \bibnamefont
  {Lindsay}},\ }\bibfield  {title} {\bibinfo {title} {Composite likelihood
  methods},\ }\href@noop {} {\bibfield  {journal} {\bibinfo  {journal}
  {Contemp. Math.}\ }\textbf {\bibinfo {volume} {80}},\ \bibinfo {pages} {221}
  (\bibinfo {year} {1988})}\BibitemShut {NoStop}%
\bibitem [{\citenamefont {Varin}\ \emph {et~al.}(2011)\citenamefont {Varin},
  \citenamefont {Reid},\ and\ \citenamefont {Firth}}]{varin2011}%
  \BibitemOpen
  \bibfield  {author} {\bibinfo {author} {\bibfnamefont {C.}~\bibnamefont
  {Varin}}, \bibinfo {author} {\bibfnamefont {N.}~\bibnamefont {Reid}},\ and\
  \bibinfo {author} {\bibfnamefont {D.}~\bibnamefont {Firth}},\ }\bibfield
  {title} {\bibinfo {title} {An overview of composite likelihood methods},\
  }\href@noop {} {\bibfield  {journal} {\bibinfo  {journal} {Stat. Sin.}\
  }\textbf {\bibinfo {volume} {21}},\ \bibinfo {pages} {5} (\bibinfo {year}
  {2011})}\BibitemShut {NoStop}%
\bibitem [{\citenamefont {White}(1982)}]{white1982}%
  \BibitemOpen
  \bibfield  {author} {\bibinfo {author} {\bibfnamefont {H.}~\bibnamefont
  {White}},\ }\bibfield  {title} {\bibinfo {title} {Maximum likelihood
  estimation of misspecified models},\ }\href@noop {} {\bibfield  {journal}
  {\bibinfo  {journal} {Econometrica}\ }\textbf {\bibinfo {volume} {50}},\
  \bibinfo {pages} {1} (\bibinfo {year} {1982})}\BibitemShut {NoStop}%
\bibitem [{\citenamefont {Kelsey}\ \emph {et~al.}(2023)\citenamefont {Kelsey}
  \emph {et~al.}}]{g4cmp}%
  \BibitemOpen
  \bibfield  {author} {\bibinfo {author} {\bibfnamefont {M.~H.}\ \bibnamefont
  {Kelsey}} \emph {et~al.},\ }\bibfield  {title} {\bibinfo {title} {{G4CMP}:
  Condensed matter physics simulation using the {Geant4} toolkit},\ }\href@noop
  {} {\bibfield  {journal} {\bibinfo  {journal} {Nucl. Instrum. Methods Phys.
  Res. A}\ }\textbf {\bibinfo {volume} {1055}},\ \bibinfo {pages} {168473}
  (\bibinfo {year} {2023})}\BibitemShut {NoStop}%
\bibitem [{\citenamefont {Vallero}\ \emph
  {et~al.}(2026{\natexlab{a}})\citenamefont {Vallero}, \citenamefont
  {Casagranda}, \citenamefont {Vella},\ and\ \citenamefont
  {Rech}}]{vallero2025}%
  \BibitemOpen
  \bibfield  {author} {\bibinfo {author} {\bibfnamefont {M.}~\bibnamefont
  {Vallero}}, \bibinfo {author} {\bibfnamefont {G.}~\bibnamefont {Casagranda}},
  \bibinfo {author} {\bibfnamefont {F.}~\bibnamefont {Vella}},\ and\ \bibinfo
  {author} {\bibfnamefont {P.}~\bibnamefont {Rech}},\ }\bibfield  {title}
  {\bibinfo {title} {Radiation-induced fault detection in superconducting
  quantum devices},\ }\href@noop {} {\bibfield  {journal} {\bibinfo  {journal}
  {Adv. Quantum Technol.}\ }\textbf {\bibinfo {volume} {9}},\ \bibinfo {pages}
  {e00469} (\bibinfo {year} {2026}{\natexlab{a}})},\ \Eprint
  {https://arxiv.org/abs/2506.16834} {arXiv:2506.16834} \BibitemShut {NoStop}%
\bibitem [{\citenamefont {Viola}\ and\ \citenamefont
  {Lloyd}(1998)}]{viola1998}%
  \BibitemOpen
  \bibfield  {author} {\bibinfo {author} {\bibfnamefont {L.}~\bibnamefont
  {Viola}}\ and\ \bibinfo {author} {\bibfnamefont {S.}~\bibnamefont {Lloyd}},\
  }\bibfield  {title} {\bibinfo {title} {Dynamical suppression of decoherence
  in two-state quantum systems},\ }\href@noop {} {\bibfield  {journal}
  {\bibinfo  {journal} {Phys. Rev. A}\ }\textbf {\bibinfo {volume} {58}},\
  \bibinfo {pages} {2733} (\bibinfo {year} {1998})}\BibitemShut {NoStop}%
\bibitem [{\citenamefont {Blais}\ \emph {et~al.}(2021)\citenamefont {Blais},
  \citenamefont {Grimsmo}, \citenamefont {Girvin},\ and\ \citenamefont
  {Wallraff}}]{blais2021}%
  \BibitemOpen
  \bibfield  {author} {\bibinfo {author} {\bibfnamefont {A.}~\bibnamefont
  {Blais}}, \bibinfo {author} {\bibfnamefont {A.~L.}\ \bibnamefont {Grimsmo}},
  \bibinfo {author} {\bibfnamefont {S.~M.}\ \bibnamefont {Girvin}},\ and\
  \bibinfo {author} {\bibfnamefont {A.}~\bibnamefont {Wallraff}},\ }\bibfield
  {title} {\bibinfo {title} {Circuit quantum electrodynamics},\ }\href@noop {}
  {\bibfield  {journal} {\bibinfo  {journal} {Rev. Mod. Phys.}\ }\textbf
  {\bibinfo {volume} {93}},\ \bibinfo {pages} {025005} (\bibinfo {year}
  {2021})}\BibitemShut {NoStop}%
\bibitem [{\citenamefont {Xu}\ \emph {et~al.}(2022)\citenamefont {Xu} \emph
  {et~al.}}]{xu2022}%
  \BibitemOpen
  \bibfield  {author} {\bibinfo {author} {\bibfnamefont {Q.}~\bibnamefont {Xu}}
  \emph {et~al.},\ }\bibfield  {title} {\bibinfo {title} {Distributed quantum
  error correction for chip-level catastrophic errors},\ }\href@noop {}
  {\bibfield  {journal} {\bibinfo  {journal} {Phys. Rev. Lett.}\ }\textbf
  {\bibinfo {volume} {129}},\ \bibinfo {pages} {240502} (\bibinfo {year}
  {2022})}\BibitemShut {NoStop}%
\bibitem [{\citenamefont {Vallero}\ \emph
  {et~al.}(2026{\natexlab{b}})\citenamefont {Vallero}, \citenamefont
  {Casagranda}, \citenamefont {Vella},\ and\ \citenamefont
  {Rech}}]{tetrisq2026}%
  \BibitemOpen
  \bibfield  {author} {\bibinfo {author} {\bibfnamefont {M.}~\bibnamefont
  {Vallero}}, \bibinfo {author} {\bibfnamefont {G.}~\bibnamefont {Casagranda}},
  \bibinfo {author} {\bibfnamefont {F.}~\bibnamefont {Vella}},\ and\ \bibinfo
  {author} {\bibfnamefont {P.}~\bibnamefont {Rech}},\ }\href@noop {} {\bibinfo
  {title} {{TETRIS-Q}: Tiling-based effective transient-fault reduction on
  interleaved superconducting qubits}} (\bibinfo {year} {2026}{\natexlab{b}}),\
  \Eprint {https://arxiv.org/abs/2609.05226} {arXiv:2609.05226} \BibitemShut
  {NoStop}%
\bibitem [{\citenamefont {Baity}\ \emph {et~al.}(2026)\citenamefont {Baity}
  \emph {et~al.}}]{baity2026}%
  \BibitemOpen
  \bibfield  {author} {\bibinfo {author} {\bibfnamefont {P.~G.}\ \bibnamefont
  {Baity}} \emph {et~al.},\ }\href@noop {} {\bibinfo {title} {Characterizing
  quantum error correction performance of radiation-induced errors}} (\bibinfo
  {year} {2026}),\ \Eprint {https://arxiv.org/abs/2602.06202}
  {arXiv:2602.06202} \BibitemShut {NoStop}%
\bibitem [{\citenamefont {Tan}\ \emph {et~al.}(2026)\citenamefont {Tan},
  \citenamefont {Pattison}, \citenamefont {McEwen},\ and\ \citenamefont
  {Preskill}}]{tan2026}%
  \BibitemOpen
  \bibfield  {author} {\bibinfo {author} {\bibfnamefont {S.~J.~S.}\
  \bibnamefont {Tan}}, \bibinfo {author} {\bibfnamefont {C.~A.}\ \bibnamefont
  {Pattison}}, \bibinfo {author} {\bibfnamefont {M.}~\bibnamefont {McEwen}},\
  and\ \bibinfo {author} {\bibfnamefont {J.}~\bibnamefont {Preskill}},\
  }\bibfield  {title} {\bibinfo {title} {Resilience of the surface code to
  error bursts},\ }\href@noop {} {\bibfield  {journal} {\bibinfo  {journal}
  {Phys. Rev. A}\ }\textbf {\bibinfo {volume} {113}},\ \bibinfo {pages}
  {022450} (\bibinfo {year} {2026})}\BibitemShut {NoStop}%
\bibitem [{\citenamefont {McJunkin}\ \emph {et~al.}(2026)\citenamefont
  {McJunkin} \emph {et~al.}}]{mcjunkin2026}%
  \BibitemOpen
  \bibfield  {author} {\bibinfo {author} {\bibfnamefont {T.}~\bibnamefont
  {McJunkin}} \emph {et~al.},\ }\href@noop {} {\bibinfo {title} {On-demand
  correlated errors in superconducting qubits from a particle accelerator}}
  (\bibinfo {year} {2026}),\ \Eprint {https://arxiv.org/abs/2603.13124}
  {arXiv:2603.13124} \BibitemShut {NoStop}%
\bibitem [{\citenamefont {Rothwarf}\ and\ \citenamefont
  {Taylor}(1967)}]{rothwarf1967}%
  \BibitemOpen
  \bibfield  {author} {\bibinfo {author} {\bibfnamefont {A.}~\bibnamefont
  {Rothwarf}}\ and\ \bibinfo {author} {\bibfnamefont {B.~N.}\ \bibnamefont
  {Taylor}},\ }\bibfield  {title} {\bibinfo {title} {Measurement of
  recombination lifetimes in superconductors},\ }\href@noop {} {\bibfield
  {journal} {\bibinfo  {journal} {Phys. Rev. Lett.}\ }\textbf {\bibinfo
  {volume} {19}},\ \bibinfo {pages} {27} (\bibinfo {year} {1967})}\BibitemShut
  {NoStop}%
\bibitem [{\citenamefont {Wedderburn}(1974)}]{wedderburn1974}%
  \BibitemOpen
  \bibfield  {author} {\bibinfo {author} {\bibfnamefont {R.~W.~M.}\
  \bibnamefont {Wedderburn}},\ }\bibfield  {title} {\bibinfo {title}
  {Quasi-likelihood functions, generalized linear models, and the
  {Gauss--Newton} method},\ }\href@noop {} {\bibfield  {journal} {\bibinfo
  {journal} {Biometrika}\ }\textbf {\bibinfo {volume} {61}},\ \bibinfo {pages}
  {439} (\bibinfo {year} {1974})}\BibitemShut {NoStop}%
\bibitem [{\citenamefont {McNemar}(1947)}]{mcnemar1947}%
  \BibitemOpen
  \bibfield  {author} {\bibinfo {author} {\bibfnamefont {Q.}~\bibnamefont
  {McNemar}},\ }\bibfield  {title} {\bibinfo {title} {Note on the sampling
  error of the difference between correlated proportions or percentages},\
  }\href@noop {} {\bibfield  {journal} {\bibinfo  {journal} {Psychometrika}\
  }\textbf {\bibinfo {volume} {12}},\ \bibinfo {pages} {153} (\bibinfo {year}
  {1947})}\BibitemShut {NoStop}%
\bibitem [{\citenamefont {Dempster}\ \emph {et~al.}(1977)\citenamefont
  {Dempster}, \citenamefont {Laird},\ and\ \citenamefont
  {Rubin}}]{dempster1977}%
  \BibitemOpen
  \bibfield  {author} {\bibinfo {author} {\bibfnamefont {A.~P.}\ \bibnamefont
  {Dempster}}, \bibinfo {author} {\bibfnamefont {N.~M.}\ \bibnamefont
  {Laird}},\ and\ \bibinfo {author} {\bibfnamefont {D.~B.}\ \bibnamefont
  {Rubin}},\ }\bibfield  {title} {\bibinfo {title} {Maximum likelihood from
  incomplete data via the {EM} algorithm},\ }\href@noop {} {\bibfield
  {journal} {\bibinfo  {journal} {J. R. Stat. Soc. B}\ }\textbf {\bibinfo
  {volume} {39}},\ \bibinfo {pages} {1} (\bibinfo {year} {1977})}\BibitemShut
  {NoStop}%
\end{thebibliography}%
\end{document}